\documentclass[10pt,journal,compsoc]{IEEEtran}
\IEEEoverridecommandlockouts
\usepackage{cite}
\usepackage{amsmath,amssymb,amsfonts}
\usepackage{graphicx}
\usepackage{textcomp}
\usepackage{bm}
\usepackage{array}
\usepackage[table]{xcolor}
\usepackage{booktabs}
\usepackage{hyperref}
\usepackage{multirow}

\definecolor{gray}{rgb}{0.35, 0.35, 0.35}
\definecolor{frenchblue}{rgb}{0.0, 0.45, 0.73}

\hypersetup{hidelinks}

\def\BibTeX{{\rm B\kern-.05em{\sc i\kern-.025em b}\kern-.08em
    T\kern-.1667em\lower.7ex\hbox{E}\kern-.125emX}}

\begin{document}

\title{From Signals to Evidence: Interpretable Underwater Acoustic Target Sensing\\ with Large Language Models\\--- Part III: Cooperative Sensing via Semantic Fusion}

		\author{Xiling Yao, Zhiyuan Li, Yuge Zhang, Jie Chen, Zhengqiao Zhao, Xiruo Su\\Lingji Xu, Jingdong Chen, Yixin Yang
		\IEEEcompsocitemizethanks{
\IEEEcompsocthanksitem Corresponding author: Jie Chen.
    \IEEEcompsocthanksitem   

     X. Yao, Z. Li, Y. Zhang, J. Chen, Z. Zhao, X. Su,  J.-D. Chen are with School of Artificial Intelligence, Northwestern Polytechnical University, Xi’an, Shaanxi 710129, China (emails: xilingyao@mail.nwpu.edu.cn, lzynwpu@mail.nwpu.edu.cn, zhangyuge@mail.nwpu.edu.cn, dr.jie.chen@ieee.org, zhengqiao.zhao@nwpu.edu.cn, xiruosu@nwpu.edu.cn, jchen@nwpu.edu.cn).

     L. Xu is with School of Ocean Engineering and Technology, Sun Yat-sen University, Zhuhai, 519000, Guangdong, China (xulj26@mail.sysu.edu.cn).

    Y. Yang is with School of Marine Science and Technology, Northwestern Polytechnical University, Xi’an, Shaanxi 710129, China, and also with School of Electronic and Optical Engineering, Nanjing University of Science and Technology, Nanjing, Jiangsu 210094, China (email: yxyang@nwpu.edu.cn).
    }
    }

\IEEEtitleabstractindextext{
\begin{abstract}

In underwater acoustic sensing, existing methods typically map recorded signals directly to decisions or confidence scores, offering limited insight into the physical evidence behind their outputs. The companion Parts I and II establish a sensing framework from signals to evidence with large language models (LLMs) at a single node. Distributed sensor networks further provide complementary views, yet limited communication bandwidth precludes transmitting raw waveforms or dense feature maps. Drawing on task-oriented semantic communication, we propose a cooperative sensing framework in which each node sends a compact semantic message containing physical anchors and learned spectral tokens. The anchors retain local estimates of bearing, received level, and characteristic frequencies in explicit physical units, while the tokens encode peak shapes and spectral structures that help the receiver assess the reliability of these estimates. At the fusion center, a physical knowledge base of node locations and sound propagation aligns the messages into cross-node evidence and forms candidate target positions and source parameters. An LLM then performs semantic fusion over the cross-node evidence and the evidence from individual nodes, weighing consistency across viewpoints against local ambiguities to infer target presence and physical attributes. Experiments in simulated ocean environments under varying noise conditions demonstrate that cooperative sensing with semantic fusion consistently improves target detection, localization, and attribute estimation over single-node sensing and, at the same message length, improves localization and machinery frequency estimation over physical descriptors alone.

\end{abstract}

\begin{IEEEkeywords}
Cooperative sensing, Interpretable detection, Large language models, Multi-node semantic fusion, Multichannel array processing, Evidence-grounded description
\end{IEEEkeywords}
}
\maketitle
\IEEEdisplaynontitleabstractindextext
\IEEEpeerreviewmaketitle

\section{Introduction}
\label{sec:intro}

Underwater target sensing plays a central role in maritime monitoring, navigation safety, and ocean observation~\cite{hummel2024survey,tesei2024passive}. Because electromagnetic waves attenuate rapidly in water, long-range sensing relies primarily on acoustic signals~\cite{jensen2011computational}. In many applications, sensors operate passively by recording the sound radiated by moving targets~\cite{tesei2024passive,zhu2020longrange}. However, an isolated sensor is limited by its single viewpoint~\cite{baggeroer1993overview,jensen2011computational}. Arrival direction alone cannot resolve target distance or source strength~\cite{dosso2007bayesian,dubrovinskaya2019bathymetry,shajahan2024source}, while propagation fading and local noise can easily mask weak target frequencies~\cite{Liang2024PassiveToneDetection}. Deploying a distributed sensor network overcomes these single-node limitations through multi-view observation~\cite{wax1985decentralized,zhang2024subarray,yang2026distributedacoustic,yao2026cfddc}. Sensors placed at distinct locations record sound from the same target along different paths, providing both spatial complementarity and spectral redundancy~\cite{yao2026cfddc}.

\begin{figure*}[!t]
    \centering
    \includegraphics[width=\textwidth]{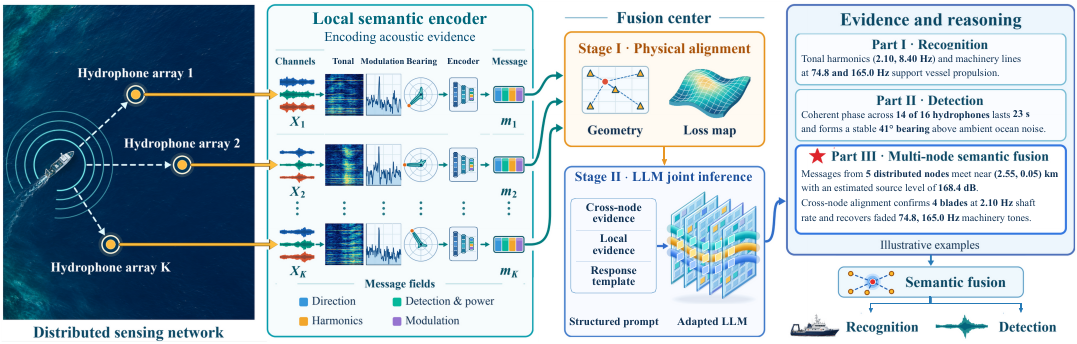}
    \caption{Conceptual overview of cooperative sensing via semantic fusion (Part III), extending the single-node evidence-grounded framework established for target recognition (Part I) and passive detection (Part II). Distributed nodes send compact messages of physical anchors and spectral tokens to a fusion center, where physical alignment and LLM-based semantic fusion combine cross-node and local evidence to estimate target presence and physical attributes.}
    \label{fig:part3_overview}
\end{figure*}

Despite these multi-view benefits, cooperative sensing in underwater networks is tightly constrained by communication bandwidth~\cite{tesei2024passive,yao2026cfddc}. The low data rates of underwater acoustic links make it difficult to send raw recordings or large feature maps to a fusion center. Task-oriented semantic communication addresses this constraint by allowing each node to send a compact representation of its observations~\cite{shao2022task,xie2022multiuser,sun2026disenib}. The encoder selects the features to transmit, and the receiver decodes them for inference~\cite{ma2023explainable,zhang2025sharedcodebook}. Nodes should therefore select the information to include in its semantic message according to the sensing task at the fusion center.

For passive underwater target sensing, the fusion center needs interpretable physical evidence that it can compare across nodes. Many statistical detectors and deep learning classifiers map signals directly to detection decisions, class labels, or confidence scores. At low signal-to-noise ratio (SNR), such outputs state what the system concludes without revealing which physical cues support the decision. Improving trustworthiness therefore requires a shift \emph{from signals to evidence}, grounding decisions in measurable physical quantities such as arrival direction, received power, and characteristic frequencies~\cite{Liang2024PassiveToneDetection}. Following this principle, the companion Part I~\cite{zhang2026part1} establishes an ordered feature–evidence–decision framework with large language models (LLMs) for target recognition, and Part II~\cite{li2026part2} extends it to single-node detection under low-SNR conditions. Both companion works focus on a sensor or array and do not address cooperative fusion over bandwidth-limited networks.

In this paper, we propose a cooperative sensing framework that extends the paradigm \emph{from signals to evidence} across multiple nodes, as illustrated in Fig.~\ref{fig:part3_overview}. Our core idea is to transmit explicit local physical evidence as the semantic payload. Each message contains two blocks. The first carries physical anchors such as the estimated bearings, received levels, and characteristic frequencies. The second carries tokens from a five-branch encoder that extracts features from the directional, tonal, and modulation spectra. The anchors provide reference angles and frequencies for decoding the tokens, while the spectral tokens help assess the reliability of the anchors. At the fusion center, a shared physical knowledge base supplies sensor locations and acoustic attenuation maps for two-stage decoding. Stage~I performs physical alignment, mapping local directional and power measurements into a common coordinate frame and matching target rotation and machinery frequencies across nodes. In Stage~II, an adapted LLM uses the cross-node and local evidence to infer target presence and physical attributes jointly.
Together, the three parts instantiate the Underwater Acoustic Physics-aware Description (UPD) framework along a common feature–evidence–decision chain, progressing from single-node recognition (Part I) and low-SNR passive detection (Part II) to bandwidth-constrained multi-node cooperative sensing (Part III).

The main contributions of this paper are summarized as follows.
\begin{enumerate}
    \item We propose a semantic fusion framework that extends UPD to multi-node cooperative sensing. Each node transmits physical anchors and learned spectral tokens in a single message. We jointly train the spectral encoder and the central decoder on five prediction tasks to preserve the evidence needed to assess the anchors.
    \item We develop a knowledge-\hspace{0pt}assisted two-stage central decoder that couples physical alignment across distributed sensors with LLM-based joint inference. The decoder uses sensor locations and propagation knowledge to relate the evidence in individual messages to the attributes of a single vessel.
    \item We conduct extensive experiments in simulated multi-node ocean environments across varying background noise levels. The results confirm that multi-node semantic fusion consistently improves target detection, localization, and attribute estimation over single-node sensing.
\end{enumerate}

The remainder of this paper is organized as follows. Section~\ref{sec:related_work} reviews related work on semantic communications, distributed underwater sensing, and audio-\hspace{0pt}language models. Section~\ref{sec:framework} presents the physical observation model and formulates the cooperative semantic fusion problem. Section~\ref{sec:method} details local evidence extraction, semantic message construction, physical alignment, and LLM-based joint inference. Section~\ref{sec:experiments} reports the simulation setup and experimental results, and Section~\ref{sec:conclusion} concludes the paper.

\textit{Notation.} Boldface lowercase and uppercase letters denote vectors and matrices, respectively, except that $\mathbf{t}_k$ and its variants denote matrices of spectral tokens. The operators $(\cdot)^{\top}$, $(\cdot)^{\mathsf{H}}$, and $\|\cdot\|_2$ denote the transpose, conjugate transpose, and Euclidean norm, respectively. For a finite set $\mathcal{A}$, $|\mathcal{A}|$ denotes its cardinality, $\varnothing$ denotes the empty set, and $\mathbb{I}(\cdot)$ denotes the indicator function equal to $1$ when its condition holds and $0$ otherwise. The sets of real numbers, positive reals, positive integers, and non-negative integers are denoted by $\mathbb{R}$, $\mathbb{R}_{+}$, $\mathbb{Z}_{+}$, and $\mathbb{Z}_{\ge 0}$, respectively, and $\mathrm{j} = \sqrt{-1}$ denotes the imaginary unit. Table~\ref{tab:notations} summarizes the notation.

\begin{table}[!t]
    \centering
    \caption{Main Notation}
    \label{tab:notations}
    \renewcommand{\arraystretch}{1.12}
    \setlength{\tabcolsep}{4.0pt}
    \footnotesize
    \begin{tabular}{@{}>{\raggedright\arraybackslash}p{0.36\columnwidth}|>{\raggedright\arraybackslash\hspace{0pt}}p{\dimexpr0.64\columnwidth-2\tabcolsep-\arrayrulewidth\relax}@{}}
        \toprule
        \textbf{Notation} & \textbf{Description} \\
        \midrule
        \multicolumn{2}{c}{\textit{\textbf{Target Attributes and Distributed Observations}}} \\
        \midrule
        $d,\ \hat{d} \in \{0, 1\}$ & True and estimated target presence \\
        $\mathbf{p},\ \hat{\mathbf{p}} \in \mathbb{R}^{2}$ & True and estimated horizontal positions \\
        $L_{\mathrm{s}},\ \widehat{L}_{\mathrm{s}} \in \mathbb{R}$ & True and estimated source levels \\
        $f_{\mathrm{s}},\ Z,\ f_{\mathrm{bpf}} = Z f_{\mathrm{s}}$ & Shaft frequency, blade count, and BPF \\
        $\mathbf{f}_{\mathrm{mach}},\ \hat{\mathbf{f}}_{\mathrm{mach}}$ & MFF vectors of lengths $L$ and $\widehat L$ \\
        $\mathcal{S}=(d,\boldsymbol{\theta})$ & Target presence and physical attributes \\
        $\widehat{\mathcal S}=(\hat d,\hat{\boldsymbol{\theta}})$ & Estimated presence and attributes \\
        $s(t),\ h_{k,m}(t)$ & Source pressure and channel impulse response at hydrophone $m$ of node $k$ \\
        $x_{k,m}(t),\ n_{k,m}(t)$ & Received pressure and ambient noise \\
        $\mathbf{X}_k \in \mathbb{R}^{M \times N}$ & Multichannel array recording at node $k$ \\
        \midrule
        \multicolumn{2}{c}{\textit{\textbf{Physical Knowledge Base and Semantic Encoding}}} \\
        \midrule
        $\mathcal{K} = (\mathcal{G},\, \mathcal{M})$ & Array locations and propagation map \\
        $\mathbf{r}_k,\ \bar{\varphi}_k(\mathbf{p})$ & Node location and bearing to the vessel \\
        $K,\ B$ & Node count and bits per node \\
        $\Phi_k,\ \Phi_{\mathrm{phy},k}$ & Node encoder and physical front end \\
        $\bar A_k,\ \zeta_k,\ D_k$ & Directional, tonal, and modulation spectra \\
        $\mathbf{a}_k,\ \mathbf{e}_k$ & Anchor vector and spectral encoder input \\
        $\mathbf{a}_k^{\mathrm{dir}},\ \mathbf{a}_k^{\mathrm{lev}}$ & Bearing and received-level anchors \\
        $\mathbf{a}_k^{\mathrm{prop}},\ \mathbf{a}_k^{\mathrm{mach}}$ & Propulsion and machinery anchors \\
        $u_k,\ \varphi_{k,1},\ \varphi_{k,2},\ c_k$ & Presence score, bearings, and sharpness \\
        $L_k^{\mathrm{rec}},\ L_{k,b}^{\mathrm{omni}},\ L_{k,b}^{\mathrm{beam}}$ & Broadband and subband received levels \\
        $f_k^{\mathrm{s}},\ f_k^{\mathrm{bpf}},\ Z_k,\ f_{k,\ell}^{\mathrm{mach}}$ & Local shaft frequency, BPF, blade count, and MFF estimates \\
        $\mathcal{E},\ \boldsymbol{\vartheta}$ & Spectral encoder and its parameters \\
        $\mathbf{t}_k$ & Matrix of $M_{\mathrm{spec}}$ spectral tokens, each of dimension $d_{\mathrm{q}}$ \\
        $\mathbf{m}_k=[\mathbf{m}_k^{\mathrm{anc}},\mathbf{m}_k^{\mathrm{spec}}]$ & Message with anchor and spectral blocks \\
        $B_{\mathrm{anc}},\ B_{\mathrm{spec}}$ & Lengths of the two blocks in bits \\
        \midrule
        \multicolumn{2}{c}{\textit{\textbf{Central Decoding and Task-Oriented Training}}} \\
        \midrule
        $\Psi,\ \Psi_{\mathrm{phy}},\ \Psi_{\mathrm{dec}}$ & Central decoder, cross-node aggregation, and joint inference \\
        $g_{\boldsymbol{\psi}},\ \mathbf{o}_k$ & Local decoder and its five outputs \\
        $\mathcal{F},\ \mathbf{h}_k,\ \mathcal{D}$ & Shared MLP, its output, and five heads \\
        $p_k^{\mathrm{dir}},\ p_k^{\mathrm{bpf}}$ & Bearing and BPF distributions \\
        $\mathbf{p}_k^Z,\ \mathbf{p}_k^{\mathrm{mach}},\ \xi_k$ & Blade-count distribution, MFF scores, and auxiliary presence logit \\
        $S_{\mathrm{dir}}(\mathbf{p}),\ S_{\mathrm{bpf}}(f)$ & Cross-node position and BPF scores \\
        $\mathcal{H}{=}(\mathcal{H}_{\mathrm{pos}},\mathcal{H}_{\mathrm{bpf}},\mathcal{H}_{\mathrm{mach}})$ & Position, BPF, and MFF candidate sets \\
        $\tilde{\mathbf{p}}_j,\ \tilde L_{\mathrm{s},j}$ & Candidate position $j$ and its associated source-level estimate \\
        $\mathbf{z}_{\mathrm{phy}},\ \mathbf{z}_k^{\mathrm{loc}}$ & Cross-node and per-node evidence \\
        $\mathcal{P},\ \mathbf{y},\ \boldsymbol{\omega}$ & Prompt, response, and LoRA weights \\
        $\eta,\ \pi_c$ & Presence log odds and inclusion probability for MFF candidate $c$ \\
        $\mathcal D_{\mathrm{tr}},\ N_{\mathrm{tr}}$ & Training set and number of segments \\
        $\mathcal{L}_{\mathrm{loc}},\ \mathcal{L}_{\mathrm{joint}}$ & Local prediction and joint inference losses \\
        \bottomrule
    \end{tabular}
\end{table}

\section{Related Work}
\label{sec:related_work}

\subsection{Task-Oriented and Multi-Sensor Semantic Communications}
\label{subsec:rw_semcom}

Semantic communication has evolved from reconstructing the semantic content of source data such as text or images~\cite{peng2024robust} toward task-\hspace{0pt}oriented inference and knowledge-\hspace{0pt}assisted coding~\cite{shao2022task,xie2022multiuser,ma2023explainable}. Instead of recovering original signals, task-\hspace{0pt}oriented frameworks transmit only compact representations needed for downstream prediction at the receiver. In multi-sensor cooperative inference, dispersed devices observe a common scene and send compressed local features for joint decision-\hspace{0pt}making. Information-\hspace{0pt}bottleneck methods train local neural encoders end-to-end to preserve predictive utility under low bit rates~\cite{shao2022task,sun2026disenib}, while multi-user frameworks merge features across distinct modalities~\cite{xie2022multiuser}. Related works on collaborative perception and distributed classification similarly select or weight informative local features to cut communication cost without losing collective accuracy~\cite{hu2022where2comm,yao2026cfddc}.

To deploy such frameworks over practical digital links, recent studies further combine discrete quantization with shared knowledge bases and explainable coding. Multi-codebook vector quantization maps continuous semantic features into compact codebook indices adapted to channel conditions~\cite{shin2026escmvq}. When transmitters and the receiver share prior knowledge offline, such as a common semantic codebook, redundant patterns do not need to be retransmitted~\cite{zhang2025sharedcodebook}. Meanwhile, explainable semantic communication disentangles latent variables and transmits components ranked by task importance to improve transparency~\cite{ma2023explainable}.

However, most multi-sensor semantic communication methods still map local signals into black-box neural latent vectors. Even with feature disentanglement or shared codebooks, these latent coordinates carry no physical units and assume multi-node features can be fused directly. In underwater environments, sensors observe a target along distinct propagation paths, so black-box latent vectors cannot be aligned using sensor coordinates and propagation physics. In contrast, our framework transmits explicit physical descriptors as the semantic message and uses a propagation knowledge base at the receiver to align multi-node observations.

\subsection{Underwater Acoustic Sensing and Cooperative Fusion}
\label{subsec:rw_uwa}

Underwater acoustic sensing detects targets and estimates their location, source strength, and characteristic frequencies from recorded sound~\cite{hummel2024survey,tesei2024passive}. At a single node, beamforming estimates sound arrival directions~\cite{uad_capon1969,Jin2023OffGridDE}, and fine-resolution spectral analysis extracts narrowband target frequency lines~\cite{Liang2024PassiveToneDetection}. Propagation-\hspace{0pt}model methods estimate target distance by matching measured signals against simulated acoustic fields~\cite{jensen2011computational,baggeroer1993overview,gemba2017adaptive,dosso2007bayesian,dubrovinskaya2019bathymetry}, while modeled transmission loss calibrates radiated source level from received power at known target positions~\cite{shajahan2024source}.

To resolve single-site ambiguity, cooperative networks fuse observations across multiple locations~\cite{tesei2024passive,yang2026distributedacoustic}, typically exchanging bearing angles for geometric triangulation~\cite{zhang2024subarray} or spatial covariance matrices for joint localization~\cite{wax1985decentralized}. However, sharing waveforms or covariance matrices incurs excessive traffic over low-rate underwater links. Conversely, sending only local decisions or a single bearing discards secondary peaks, uncertainty cues, and weak frequency lines before fusion, and seldom unifies detection, localization, source-level calibration, and mechanical frequency estimation. In contrast, our method packs soft physical candidates and reliability cues across direction, power, harmonics, and modulation into a compact message. Combined with offline sensor locations and propagation-\hspace{0pt}loss maps at the center, this design jointly infers target presence and physical attributes at low communication cost.

\subsection{Audio-Language Models for Physical Acoustic Understanding}
\label{subsec:rw_alm}

Audio-\hspace{0pt}language models connect acoustic encoders to pretrained LLMs via lightweight interfaces and parameter-efficient tuning~\cite{hu2022lora}. For instance, SALMONN couples speech and general-\hspace{0pt}audio encoders with an LLM for audio question answering and description~\cite{tang2024salmonn}, while BAT incorporates spatial cues to reason about sound directions and distances~\cite{zheng2024bat}. In underwater sensing, the companion Part~I~\cite{zhang2026part1} aligns physics-\hspace{0pt}aware acoustic tokens with an LLM to recognize vessels and describe their rotational and machinery attributes. Part~II~\cite{li2026part2} extends this single-node design to low-SNR detection, reporting target presence, bearing, and spectral lines.

\begin{figure*}[!t]
    \centering
    \includegraphics[width=\textwidth]{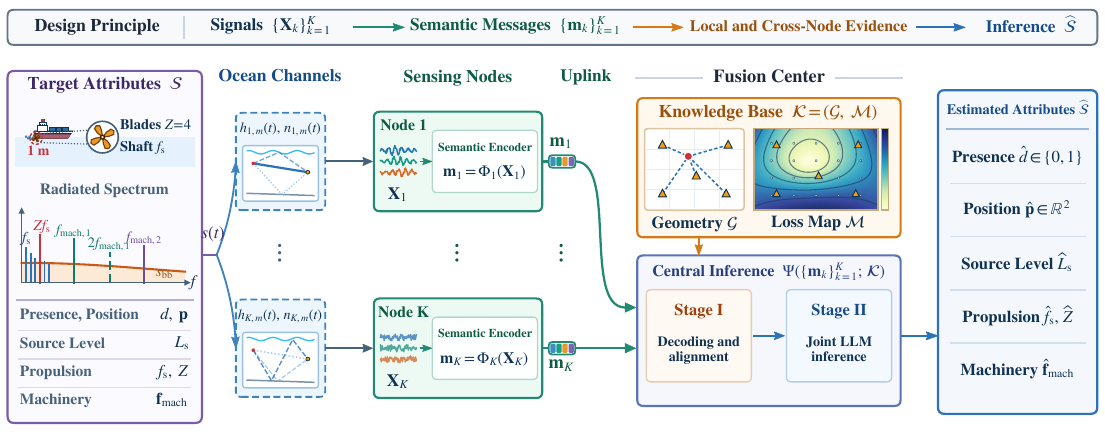}
    \caption{ Multi-node cooperative sensing model. Compact semantic messages from distributed nodes are decoded and aligned at the fusion center using sensor geometry and propagation knowledge, and jointly interpreted by an LLM to estimate target presence and physical attributes.}
    \label{fig:system_model}
\end{figure*}

However, general audio-\hspace{0pt}language models and Parts~I and~II operate at a single receiver where waveforms or dense audio token sequences enter the LLM directly. Across distributed underwater nodes, transmitting dense audio embeddings exceeds low-rate channel capacity, and feeding unaligned multi-node measurements directly into an LLM ignores known sensor geometry and propagation laws. In contrast, our work extends LLM reasoning to bandwidth-\hspace{0pt}limited multi-node sensing via a two-stage central decoder. Each node transmits a compact message containing physical anchors and learned spectral tokens. At the fusion center, physical alignment first uses propagation knowledge to form cross-node parameter candidates. An adapted LLM then combines these aligned candidates with local evidence from individual nodes to infer target presence and physical attributes.

\section{System Model and Problem Formulation}
\label{sec:framework}

This section establishes the multi-node semantic fusion framework for passive vessel sensing (Fig.~\ref{fig:system_model}). We define the acoustic source model and the target attributes to be estimated, introduce the distributed observation model and physical knowledge base, and formulate the semantic encoding and decoding problem.

\subsection{Acoustic Source Model and Target Attributes}
\label{sec:source_char}

We consider passive vessel sensing in a monitored ocean region over an observation interval $[0, T)$~\cite{hummel2024survey,tesei2024passive}, during which at most one vessel is active. Let $d \in \{0, 1\}$ denote the target-presence indicator, with $d = 1$ for target presence and $d = 0$ for ambient noise alone. When $d=1$, we seek to estimate the vessel's horizontal position $\mathbf{p}=[x_{\mathrm{s}},y_{\mathrm{s}}]^{\top}\in\mathbb{R}^2$.

At a $1\,\mathrm{m}$ reference distance, the radiated acoustic pressure $s(t) \in \mathbb{R}$ combines narrowband harmonics and modulated cavitation noise~\cite{zhu2020longrange,hummel2024survey,zhang2026part1} as
\begin{subequations}
\begin{equation}
    s(t) =
    \underbrace{s_{\mathrm{prop}}(t) + s_{\mathrm{mach}}(t)}_{\text{harmonic components}}
    +
    \underbrace{\bigl(1 + m_{\mathrm{cav}}(t)\bigr)s_{\mathrm{bb}}(t)}_{\text{modulated broadband component}}.
    \label{eq:p3_source_model}
\end{equation}
Its mean-square pressure over frequency band $\mathcal{B} \subset \mathbb{R}_{+}$ defines the wideband source level (SL) $L_{\mathrm{s}} \in \mathbb{R}$ (in $\mathrm{dB\ re\ }1\,\mu\mathrm{Pa}$)~\cite{shajahan2024source}.
The propulsion component $s_{\mathrm{prop}}(t)$ contains harmonics of the shaft frequency $f_{\mathrm{s}}\in\mathbb{R}_{+}$. Let $\mathcal{Z}\subset\mathbb{Z}_{+}$ denote the set of possible blade counts. A propeller with $Z\in\mathcal{Z}$ blades produces $Z$ blade passages per shaft revolution. The blade-passing frequency (BPF) is therefore
\begin{equation}
    f_{\mathrm{bpf}}=Z f_{\mathrm{s}}.
    \label{eq:p3_bpf_relation}
\end{equation}
\end{subequations}
Shaft harmonics at multiples of the BPF are particularly prominent. The term $s_{\mathrm{mach}}(t)$ combines $L \in \mathbb{Z}_{\ge 0}$ harmonic series generated by onboard machinery. The vector of machinery fundamental frequencies (MFFs), sorted in ascending order, is $\mathbf{f}_{\mathrm{mach}} = [f_{\mathrm{mach},1}, \ldots, f_{\mathrm{mach},L}]^{\top} \in \mathbb{R}_{+}^{L}$. Here $L$ is unknown, and $\mathbf{f}_\mathrm{mach}$ is empty when $L=0$. Moreover, $s_{\mathrm{bb}}(t)$ is high-frequency broadband cavitation noise modulated by periodic envelope $m_{\mathrm{cav}}(t)$ at $f_{\mathrm{bpf}}$ with sidebands at multiples of $f_{\mathrm{s}}$.

For each observation interval, the sensing task is to determine whether a vessel is present and, if so, to estimate its physical attributes. We represent the target attributes by $\mathcal{S}=(d,\boldsymbol{\theta})$, where
\begin{equation}
    \boldsymbol{\theta} =
    \begin{cases}
        \varnothing, & d=0,\\
        \bigl[\mathbf{p}^{\top},\,L_{\mathrm{s}},\,f_{\mathrm{s}},\,Z,\,\mathbf{f}_{\mathrm{mach}}^{\top}\bigr]^{\top}, & d=1.
    \end{cases}
    \label{eq:p3_source_attributes}
\end{equation}%
Here $\varnothing$ denotes an empty attribute field. When a vessel is present, $\boldsymbol{\theta}\in\mathbb{R}^{5+L}$ contains its horizontal position, source level, shaft frequency, blade count, and $L$ MFFs.

\subsection{Distributed Observation Model}
\label{sec:single_node}

We consider a sensor network composed of $K \in \mathbb{Z}_{+}$ spatially distributed sensing nodes that observe the monitored ocean region synchronously over $[0, T)$. Node $k \in \{1, \ldots, K\}$ is deployed at $\mathbf{r}_k = [\mathbf{p}_k^{\top}, z_k]^{\top} \in \mathbb{R}^{3}$ with horizontal coordinate $\mathbf{p}_k = [x_k, y_k]^{\top} \in \mathbb{R}^{2}$ and depth $z_k \in \mathbb{R}$. It carries $M \in \mathbb{Z}_{+}$ hydrophones at horizontal offsets $\{\mathbf{d}_{k,m}\}_{m=1}^{M} \subset \mathbb{R}^{2}$. As illustrated in Fig.~\ref{fig:system_model}, the radiated sound $s(t)$ experiences underwater multipath propagation and ambient noise before reaching each array. The acoustic pressure at hydrophone $m$ of node $k$ is
\begin{equation}
    x_{k,m}(t)=d\,\bigl(h_{k,m} * s\bigr)(t)+n_{k,m}(t),
    \label{eq:p3_observation}
\end{equation}
where $*$ denotes convolution in time and $h_{k,m}(t)$ is the multipath impulse response from the vessel to that hydrophone. When $d=0$, the hydrophone records only ambient noise $n_{k,m}(t)$. The $M$ hydrophone signals form the array observation $\mathbf{x}_k(t)=[x_{k,1}(t),\ldots,x_{k,M}(t)]^\top\in\mathbb R^M$. Sampling $\mathbf{x}_k(t)$ at interval $\Delta t = T / N$ over $N \in \mathbb{Z}_{+}$ instants yields the local recording $\mathbf{X}_k = \bigl[\mathbf{x}_k(0),\, \ldots,\, \mathbf{x}_k((N-1)\Delta t)\bigr] \in \mathbb{R}^{M \times N}$.

At an isolated node, far-field array processing estimates sound arrival direction without resolving target distance~\cite{baggeroer1993overview,li2026part2}. Target position $\mathbf{p}$ and source level $L_{\mathrm{s}}$ therefore remain coupled in the received power. Meanwhile, multipath fading and local ambient noise can obscure weak harmonic or modulation lines at a single site~\cite{jensen2011computational}. Each distributed node thus provides a distinct yet complementary view of the monitored scene~\cite{yao2026cfddc}. Combining these views across the $K$ nodes at a fusion center overcomes single-node ambiguities. In this work, because underwater acoustic channels have limited bandwidth, each node transmits compact, task-relevant semantic information.

\subsection{Physical Knowledge Base}
\label{subsec:knowledge_base}

In semantic communication, a knowledge base leverages prior task and environmental information to reduce transmission overhead and assist semantic decoding at the receiver~\cite{ma2023explainable,zhang2025sharedcodebook}. In our sensing network, the fusion center maintains an offline physical knowledge base $\mathcal{K} = (\mathcal{G}, \mathcal{M})$ describing the known deployment geometry and acoustic propagation environment. First, $\mathcal{G} = \{\mathbf{r}_k\}_{k=1}^{K}$ stores the 3D coordinates of the $K$ sensing nodes. For a candidate position $\mathbf{p}$, the node coordinates determine the bearing $\bar{\varphi}_k(\mathbf{p})\in[0^\circ,360^\circ)$ from each node $k$ to $\mathbf{p}$. Second, the propagation map $\mathcal{M}=(\{\bar{\mathbf{p}}_g\}_{g=1}^{Q},\mathbf{L})$ covers $Q$ reference positions $\bar{\mathbf{p}}_g\in\mathbb{R}^2$. Each entry $\ell_{g,k}$ of $\mathbf{L}\in\mathbb{R}^{Q\times K}$ gives the predicted transmission loss in decibels from position $\bar{\mathbf{p}}_g$ to node $k$~\cite{jensen2011computational}.

At the fusion center, $\mathcal{K}$ fulfills two essential functions. First, because node coordinates and propagation losses are already available in $\mathcal{K}$, the sensing nodes do not transmit known environmental parameters. Second, because the $K$ nodes observe the ocean region from distinct locations through different acoustic paths, the same vessel yields different arrival angles and different received levels across nodes. For each candidate position $\mathbf{p}$, the fusion center uses $\mathcal{G}$ to predict the bearing $\bar{\varphi}_k(\mathbf{p})$ at each node. It compares these bearings with the directional evidence in the messages. For each retained position, it uses the transmission losses in $\mathcal{M}$ to correct the received levels for attenuation along each path and estimate the source level $L_{\mathrm{s}}$.

\subsection{Cooperative Semantic Fusion and Problem Formulation}
\label{subsec:distributed_communication}

At the fusion center, multi-node observations from distinct viewpoints are combined with the knowledge base $\mathcal{K}$ to infer unified target attributes $\mathcal{S}$. To work with $\mathcal{K}$, the transmitted semantic messages retain physical reference scales in angle, power, and frequency instead of unitless latent vectors. Over bandwidth-limited underwater links~\cite{tesei2024passive,shao2022task}, each node $k$ encodes its recording $\mathbf{X}_k$ into a compact semantic message, and the fusion center decodes the target attribute estimate with $\mathcal{K}$ as~\cite{shao2022task,sun2026disenib}
\begin{subequations}
\label{eq:p3_multi_node}
\begin{align}
    \mathbf{m}_k &= \Phi_k(\mathbf{X}_k) \in \{0, 1\}^{B}, \quad k = 1, \ldots, K, \label{eq:p3_node_enc} \\
    \widehat{\mathcal{S}} &= \Psi\bigl(\{\mathbf{m}_k\}_{k=1}^{K};\, \mathcal{K}\bigr), \label{eq:p3_joint_dec}
\end{align}
\end{subequations}
where $\Phi_k(\cdot)$ denotes the semantic encoder at node $k$ outputting a $B$-bit message $\mathbf{m}_k$ ($B \in \mathbb{Z}_{+}$). The central semantic decoder $\Psi$ maps the $K$ messages and the knowledge base $\mathcal{K}$ to the estimated target attributes $\widehat{\mathcal{S}}=(\hat{d},\hat{\boldsymbol{\theta}})$. Following~\eqref{eq:p3_source_attributes}, $\hat{\boldsymbol{\theta}}=\varnothing$ when $\hat{d}=0$. For $\hat{d}=1$, $\hat{\boldsymbol{\theta}}\in\mathbb{R}^{5+\widehat{L}}$ lists the estimated attributes in the same order as $\boldsymbol{\theta}$, where $\widehat{L}$ is the number of reported MFFs.

Given physical knowledge $\mathcal{K}$ and a training dataset $\mathcal{D}_{\mathrm{tr}} = \bigl\{\bigl(\{\mathbf{X}_k^{(n)}\}_{k=1}^{K},\, \mathcal{S}^{(n)}\bigr)\bigr\}_{n=1}^{N_{\mathrm{tr}}}$ of $N_{\mathrm{tr}} \in \mathbb{Z}_{+}$ labeled observation segments, we aim to design $\{\Phi_k\}_{k=1}^{K}$ and $\Psi(\cdot;\, \mathcal{K})$ to estimate $\mathcal{S}$ from $\{\mathbf{X}_k\}_{k=1}^{K}$. This requires detecting target presence $d$ across all segments and estimating $\boldsymbol{\theta}$ when $d = 1$. Since the $K$ nodes observe the scene from distinct locations $\mathcal{G}$ through different propagation paths $\mathcal{M}$, the messages $\{\mathbf{m}_k\}_{k=1}^{K}$ represent node-centric measurements. They cannot be directly merged without $\mathcal{K}$, while multipath fading and ambient noise can leave local estimates ambiguous or partially missing across nodes. Solving~\eqref{eq:p3_multi_node} under limited uplink rates therefore calls for combining physical acoustic modeling with data-driven semantic learning across both node encoding and central decoding.

\section{Proposed Method}
\label{sec:method}

\begin{figure*}[!t]
    \centering
    \includegraphics[width=\textwidth]{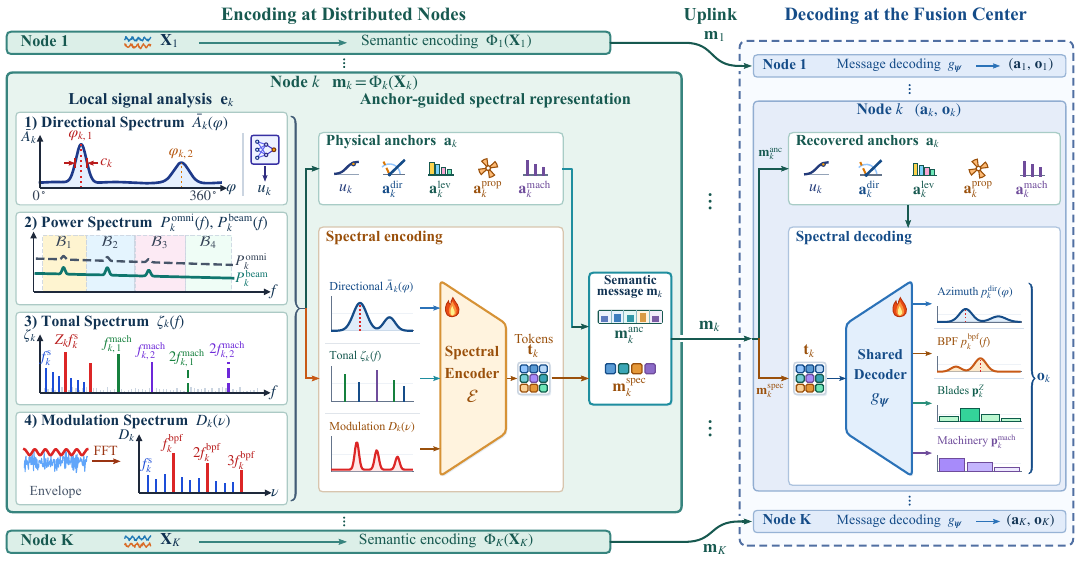}
    \caption{Multi-node semantic encoding and per-node message decoding across $K$ distributed nodes. Using node~$k$ as an example, we show how the physical anchors $\mathbf{a}_k$ and encoded spectral tokens $\mathbf{t}_k$ form the semantic message $\mathbf{m}_k$. The fusion center recovers $\mathbf{a}_k$ and uses the shared decoder $g_{\boldsymbol{\psi}}$ to obtain the local predictions $\mathbf{o}_k$.}
    \label{fig:semantic_message}
\end{figure*}

The sensing nodes observe the same region through different acoustic paths (Fig.~\ref{fig:cross_stage_routing}). To convey the evidence needed for joint inference within the $B$-bit budget, each node encodes its observation as a semantic message comprising \emph{physical anchors} and \emph{learned spectral representations} (Fig.~\ref{fig:semantic_message}).

The central semantic decoder $\Psi$ in~\eqref{eq:p3_joint_dec} operates in two stages. In Stage~I, the fusion center decodes the individual messages and uses the physical knowledge base to obtain preliminary estimates of the vessel's attributes and determine which messages support each estimate. In Stage~II, an adapted LLM jointly interprets the local and cross-node evidence to determine whether a vessel is present and, if so, estimate its physical attributes.

\subsection{Physics-Aware Semantic Encoding}
\label{subsec:semantic_encoding}

Local physical estimates provide explicit references for multi-node inference, yet their reliability can be difficult to assess from the estimates alone. As illustrated in Fig.~\ref{fig:cross_stage_routing}, two nodes reporting the same primary bearing may exhibit markedly different peak widths and secondary peaks in their directional spectra.

To preserve such information, each node combines physical anchors with learned representations of the directional, tonal, and modulation spectra. The anchors retain local estimates of arrival direction, received power, and characteristic frequencies. The neural encoder captures the shapes and relative strengths of peaks in these spectra. All nodes share the same physical front end and spectral encoder. The fusion center uses these spectral features together with the anchors to assess the reliability of the local estimates.

\subsubsection{Physical Anchors and Acoustic Spectra}

The physical front end extracts arrival direction, received power, tonal harmonics, and envelope modulation from the multichannel observation $\mathbf{X}_k$. The estimated arrival direction guides beamforming for power and spectral analysis.

\noindent\textbf{Arrival direction.}
Node $k$ computes a broadband directional spectrum $\bar{A}_k(\varphi)$ using minimum variance distortionless response (MVDR) beamforming~\cite{uad_capon1969}, where $\varphi \in [0^\circ, 360^\circ)$ denotes the candidate azimuth. The azimuth of its dominant peak defines the primary bearing $\varphi_{k,1}$, while a separated secondary peak $\varphi_{k,2}$ retains an alternative direction of arrival. The concentration of $\bar{A}_k(\varphi)$ over the full azimuth grid defines a directional sharpness score $c_k \in [0, 1]$. The two bearings and this score form the directional anchors $\mathbf{a}_k^{\mathrm{dir}}=[\varphi_{k,1},\varphi_{k,2},c_k]^\top\in\mathbb{R}^3$. 
A temporal detection network combines short-time Fourier transform (STFT) features and directional features through cross-attention, followed by a sigmoid layer that yields the local target-presence score $u_k \in [0, 1]$.

\noindent\textbf{Received power.}
Steering the array toward $\varphi_{k,1}$ enhances acoustic components arriving from the primary bearing. The node computes the broadband received level $L_k^{\mathrm{rec}}$ from the omnidirectional power spectrum. For each subband $b$, it also measures the omnidirectional power level $L_{k,b}^{\mathrm{omni}}$ and its beamformed counterpart $L_{k,b}^{\mathrm{beam}}$. The broadband level and the two sets of four subband levels form the received-level anchors $\mathbf{a}_k^{\mathrm{lev}}=\bigl[L_k^{\mathrm{rec}},(L_{k,b}^{\mathrm{omni}})_{b=1}^{4},(L_{k,b}^{\mathrm{beam}})_{b=1}^{4}\bigr]^\top\in\mathbb{R}^{9}$.

\noindent\textbf{Tonal harmonics.}
We apply low-frequency analysis and recording (LOFAR)~\cite{du2024qiandaoear22} to the beamformed signal to extract the harmonic components in~\eqref{eq:p3_source_model}. Normalizing the resulting tonal spectrum against the local spectral background yields $\zeta_k(f)$, where $f$ denotes acoustic frequency. By summing peak strengths across harmonics, the node obtains a shaft-frequency estimate $f_k^{\mathrm{s}}\in\mathbb{R}_{+}$, a blade-count estimate $Z_k$, and $L_k\in\mathbb{Z}_{\geq 0}$ MFF estimates $\{f_{k,\ell}^{\mathrm{mach}}\}_{\ell=1}^{L_k}$.

\noindent\textbf{Envelope modulation.}
To capture the modulated broadband component in~\eqref{eq:p3_source_model}, we apply detection of envelope modulation on noise (DEMON)~\cite{hummel2024survey} to the beamformed signal in the carrier band $\mathcal{B}_{\mathrm{dem}}$. The normalized spectrum of its squared envelope, $D_k(\nu)$, describes the modulation at frequency $\nu$. Its harmonic peaks provide a local BPF estimate $f_k^{\mathrm{bpf}}$ and its salience, while the sideband score $s_k^{\mathrm{side}}(Z)$ measures the support for each blade count $Z\in\mathcal{Z}$.

We group the frequency estimates and their supporting evidence into two subvectors. The propulsion anchors $\mathbf{a}_k^{\mathrm{prop}}\in\mathbb{R}^{6+|\mathcal{Z}|}$ comprise $f_k^{\mathrm{s}}$ and $f_k^{\mathrm{bpf}}$ with their salience scores, $Z_k$ with its confidence score, and one sideband score $s_k^{\mathrm{side}}(Z)$ per blade count. For each reported MFF, the machinery anchors $\mathbf{a}_k^{\mathrm{mach}}\in\mathbb{R}^{3L_k}$ contain the frequency $f_{k,\ell}^{\mathrm{mach}}$, its salience, and its harmonic count.

Node $k$ concatenates the presence score $u_k$ and the four groups of anchors into a column vector,
\begin{equation}
    \mathbf{a}_k=\operatorname{Concat}\bigl(u_k,\mathbf{a}_k^{\mathrm{dir}},\mathbf{a}_k^{\mathrm{lev}},\mathbf{a}_k^{\mathrm{prop}},\mathbf{a}_k^{\mathrm{mach}}\bigr)\in\mathbb{R}^{d_{\mathrm{anc},k}},
    \label{eq:p3_anchors}
\end{equation}%
where $d_{\mathrm{anc},k}=19+|\mathcal{Z}|+3L_k$ for $L_k$ estimated MFFs.


The physical front end $\Phi_{\mathrm{phy},k}$ combines the anchors and the three spectra to form the input to the spectral encoder,
\begin{equation}
    \begin{aligned}
    \mathbf{e}_k
    &= \Phi_{\mathrm{phy},k}(\mathbf{X}_k)
    = \bigl(\mathbf{a}_k,\bar{A}_k,\zeta_k,D_k\bigr)\\
    &\in\mathbb{R}^{d_{\mathrm{anc},k}}\times\mathbb{R}^{N_\varphi}
    \times\mathbb{R}^{N_f}\times\mathbb{R}^{N_\nu}.
    \end{aligned}
    \label{eq:p3_local_evidence}
\end{equation}
Here $\times$ denotes the Cartesian product, and $N_\varphi$, $N_f$, and $N_\nu$ count the azimuth, acoustic frequency, and modulation frequency bins before resampling. 

\subsubsection{Anchor-Guided Spectral Representation}
\label{subsubsec:anchor_encoding}
All $K$ nodes share the five-branch spectral encoder (Fig.~\ref{fig:semantic_message}). Each branch has its own trainable parameters. Multipath and ambient noise can obscure a harmonic or create competing peaks. To assess the reliability of the anchors, the fusion center needs additional evidence both near them and at other bearings and frequencies.

The branches $\mathcal{E}^{\mathrm{dir}}$, $\mathcal{E}^{\mathrm{ton}}$, and $\mathcal{E}^{\mathrm{mod}}$ use one-dimensional convolutional neural networks (1D-CNNs) to learn peak shapes and spacing in the three spectra of~\eqref{eq:p3_local_evidence}. Two multilayer perceptrons (MLPs), $\mathcal{E}^{\mathrm{mach}}$ and $\mathcal{E}^{\mathrm{blade}}$, examine the harmonics of each estimated MFF and the sidebands predicted by each blade count, respectively.

\begin{subequations}
\label{eq:p3_branch_maps}
\noindent\textbf{Directional branch.}
Nodes viewing a vessel from different locations can observe similar peak shapes at very different azimuths. Node $k$ circularly shifts $\bar{A}_k$ to place its primary bearing $\varphi_{k,1}$ at $\Delta\varphi=0^\circ$. From the shifted and normalized spectrum $\widetilde A_k\in\mathbb{R}^{N_\varphi}$, the CNN encodes the main-lobe shape and the relative positions and strengths of other peaks,
\begin{equation}
    \mathbf{t}_k^{\mathrm{dir}}=\mathcal{E}^{\mathrm{dir}}(\widetilde{A}_k)
    \in\mathbb{R}^{M_{\mathrm{dir}}\times d_{\mathrm{q}}}.
    \label{eq:p3_dir_encoder}
\end{equation}

\noindent\textbf{Tonal branch.}
A vessel's MFFs are common to all nodes, but attenuation along each propagation path changes the strengths of their harmonics. To preserve weak lines at their absolute frequencies, the CNN encodes the entire LOFAR spectrum $\zeta_k\in\mathbb{R}^{N_f}$,
\begin{equation}
    \mathbf{t}_k^{\mathrm{ton}}=\mathcal{E}^{\mathrm{ton}}(\zeta_k)
    \in\mathbb{R}^{M_{\mathrm{ton}}\times d_{\mathrm{q}}}.
    \label{eq:p3_lof_encoder}
\end{equation}

\noindent\textbf{Modulation branch.}
The BPF and its harmonics shift together with shaft speed. Node $k$ resamples $D_k(\nu)$ on a common grid of ratios $r=\nu/f_k^{\mathrm{bpf}}$. With each node's estimated BPF at $r=1$, the CNN learns relative peak spacing from $\widetilde{D}_k\in\mathbb{R}^{N_r}$,
\begin{equation}
    \mathbf{t}_k^{\mathrm{mod}}=\mathcal{E}^{\mathrm{mod}}(\widetilde{D}_k)
    \in\mathbb{R}^{M_{\mathrm{mod}}\times d_{\mathrm{q}}}.
    \label{eq:p3_dem_encoder}
\end{equation}

\noindent\textbf{Machinery-harmonic branch.}
To check whether the harmonics support an MFF estimate $f_{k,\ell}^{\mathrm{mach}}$, node $k$ samples the LOFAR spectrum near the first $H$ multiples of this frequency. Row $m$ of $\mathbf{U}_{k,\ell}^{\mathrm{mach}}\in\mathbb{R}^{H\times J_f}$ contains $J_f$ samples centered on the bin nearest to $m f_{k,\ell}^{\mathrm{mach}}$. These samples describe the local peak shapes around the $m$th harmonic. To distinguish similar harmonic structures at different frequencies, node $k$ also provides the MFF on a logarithmic scale as a separate input. The same MLP $\mathcal{E}^{\mathrm{mach}}$ encodes each MFF estimate $f_{k,\ell}^{\mathrm{mach}}$ together with its harmonic samples $\mathbf{U}_{k,\ell}^{\mathrm{mach}}$,
\begin{equation}
    \mathbf{t}_{k,\ell}^{\mathrm{mach}}
    =\mathcal{E}^{\mathrm{mach}}\bigl(\mathbf{U}_{k,\ell}^{\mathrm{mach}},f_{k,\ell}^{\mathrm{mach}}\bigr)
    \in\mathbb{R}^{(M_{\mathrm{mach}}/L_{\max})\times d_{\mathrm{q}}}.
    \label{eq:p3_mach_encoder}
\end{equation}
For up to $L_{\max}$ MFF estimates, node $k$ concatenates the tokens by row as $\mathbf{t}_k^{\mathrm{mach}}=\operatorname{Concat}_{\ell=1}^{L_{\max}}(\mathbf{t}_{k,\ell}^{\mathrm{mach}})\in\mathbb{R}^{M_{\mathrm{mach}}\times d_{\mathrm{q}}}$.

\noindent\textbf{Blade-count branch.}
Different blade counts can yield the same BPF at different shaft speeds. By~\eqref{eq:p3_bpf_relation}, each $Z\in\mathcal{Z}$ predicts sidebands spaced $1/Z$ apart around $r=1$. Node $k$ groups peak strengths near these sidebands by blade count. The second MLP compares these patterns using the concatenated vector $\mathbf{u}_k^{\mathrm{side}}\in\mathbb{R}^{N_{\mathrm{side}}}$,
\begin{equation}
    \mathbf{t}_k^{\mathrm{blade}}=\mathcal{E}^{\mathrm{blade}}(\mathbf{u}_k^{\mathrm{side}})
    \in\mathbb{R}^{M_{\mathrm{blade}}\times d_{\mathrm{q}}}.
    \label{eq:p3_blade_encoder}
\end{equation}
\end{subequations}

Node $k$ concatenates the branch outputs by row to form the spectral token matrix
\begin{equation}
    \thinmuskip=1.5mu
    \thickmuskip=3mu
    \begin{aligned}
    \mathbf{t}_k &=\mathcal{E}(\mathbf{e}_k)\\
    &=\operatorname{Concat}(\mathbf{t}_k^{\mathrm{dir}},\mathbf{t}_k^{\mathrm{mod}},\mathbf{t}_k^{\mathrm{ton}},\mathbf{t}_k^{\mathrm{mach}},\mathbf{t}_k^{\mathrm{blade}})
    \in\mathbb{R}^{M_{\mathrm{spec}}\times d_{\mathrm{q}}},
    \end{aligned}
    \label{eq:p3_spectral_encoder}
\end{equation}%
where $M_{\mathrm{spec}}=M_{\mathrm{dir}}+M_{\mathrm{mod}}+M_{\mathrm{ton}}+M_{\mathrm{mach}}+M_{\mathrm{blade}}$ is the total number of tokens and $d_{\mathrm{q}}$ is the dimension of each token.

Each node $k$ encodes the anchors $\mathbf{a}_k$ and the spectral tokens $\mathbf{t}_k$ in separate blocks of the semantic message,\footnote{The block $\mathbf{m}_k^{\mathrm{anc}}=\mathcal{Q}_{\mathrm{anc}}(\mathbf{a}_k)$ encodes the fixed-point anchors. The block $\mathbf{m}_k^{\mathrm{spec}}=\mathcal{Q}_{\mathrm{spec}}(\mathbf{t}_k)$ encodes the tokens produced by finite scalar quantization (FSQ)~\cite{mentzer2024fsq}.}
\begin{equation}
    \mathbf{m}_k=\bigl[\mathbf{m}_k^{\mathrm{anc}},\,\mathbf{m}_k^{\mathrm{spec}}\bigr].
    \label{eq:p3_packet_blocks}
\end{equation}

\subsection{Knowledge-Assisted Decoding and Alignment}
\label{subsec:physical_inference}

\begin{figure*}[!t]
    \centering
    \includegraphics[width=\textwidth]{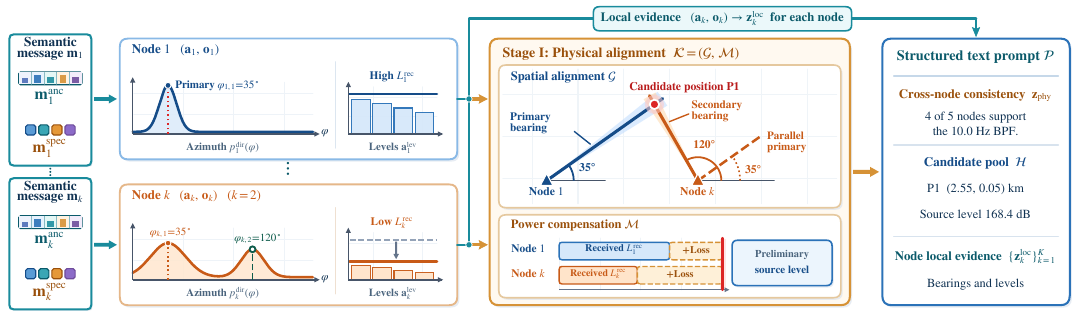}
    \caption{Physical alignment in Stage~I. The fusion center extracts local evidence $\mathbf{z}_k^{\mathrm{loc}}$ from each decoded pair $(\mathbf{a}_k,\mathbf{o}_k)$ in Fig.~\ref{fig:semantic_message}. It uses the array geometry $\mathcal{G}$ and propagation map $\mathcal{M}$ to compare bearings and received levels across nodes. The right panel shows the evidence used in the structured text prompt $\mathcal{P}$ in Fig.~\ref{fig:message_alignment}. The cross-node evidence $\mathbf{z}_{\mathrm{phy}}$ includes the candidate pool $\mathcal{H}$.}
    \label{fig:cross_stage_routing}
\end{figure*}

In Stage~I, the fusion center recovers the physical anchors and decodes the supporting spectral features from the $K$ messages in~\eqref{eq:p3_packet_blocks}. These features help assess the reliability of each node's estimates. The fusion center then combines the evidence across nodes with the physical knowledge base $\mathcal{K}$ to obtain preliminary estimates of the vessel's attributes.

\subsubsection{Physical Anchor Recovery and Spectral Decoding}
\label{subsubsec:local_decoding}
The fusion center recovers the physical anchors $\mathbf{a}_k$ from $\mathbf{m}_k^{\mathrm{anc}}$ and the spectral token matrix $\mathbf{t}_k$ from $\mathbf{m}_k^{\mathrm{spec}}$.

Different branches often capture evidence of the same physical attribute. For example, a blade count $Z$ is more likely when both the DEMON sidebands and the LOFAR shaft harmonics are spaced by $f_{\mathrm{bpf}}/Z$. A directional peak provides stronger evidence of a vessel when both spectra also exhibit harmonic structure. Decoding each group of tokens separately would overlook these relationships.

We therefore use a two-layer MLP $\mathcal{F}$ to learn how features from the five branches interact (Fig.~\ref{fig:semantic_message}). We flatten $\mathbf{t}_k$ row by row into a vector of length $M_{\mathrm{spec}}d_{\mathrm{q}}$ and compute
\begin{equation}
    \mathbf{h}_k=\mathcal{F}\bigl(\operatorname{vec}(\mathbf{t}_k^{\top})\bigr)\in\mathbb{R}^{d_{\mathrm{h}}},
    \label{eq:p3_shared_decoder}
\end{equation}
where $d_{\mathrm{h}}$ is the output dimension of $\mathcal{F}$. Five heads map $\mathbf{h}_k$ to their respective outputs. The direction and BPF heads use transposed convolutions followed by softmax. Each of the other heads uses a linear layer. The same decoder processes all $K$ messages.

\noindent\textbf{Direction head.}
The head predicts the angular offset distribution $\mathbf{p}_k^{\Delta\varphi}=\mathcal{D}^{\mathrm{dir}}(\mathbf{h}_k)\in[0,1]^{N_\varphi}$. The decoder shifts $\mathbf{p}_k^{\Delta\varphi}$ by the primary bearing $\varphi_{k,1}$ to obtain the azimuth distribution $p_k^{\mathrm{dir}}(\varphi)$.

\noindent\textbf{BPF head.}
The head predicts a distribution $\mathbf{p}_k^r=\mathcal{D}^{\mathrm{bpf}}(\mathbf{h}_k)\in[0,1]^{N_r}$ over frequency ratios $r$. The decoder uses the BPF reference $\tilde{f}_k^{\mathrm{bpf}}$ to convert $\mathbf{p}_k^r$ into $p_k^{\mathrm{bpf}}(f)$ on a common frequency grid.

\noindent\textbf{Blade-count head.}
Since each propeller has a single blade count, the head uses a softmax to produce the distribution $\mathbf{p}_k^Z=\mathcal{D}^{\mathrm{blade}}(\mathbf{h}_k)\in[0,1]^{|\mathcal{Z}|}$, with one probability for each blade count $Z\in\mathcal{Z}$.

\noindent\textbf{MFF confidence head.}
For each estimate $f_{k,\ell}^{\mathrm{mach}}$ in $\mathbf{a}_k$, the head predicts the probability of a match with a true MFF. Several MFFs can coexist, so the head applies a separate sigmoid to each output. The vector $\mathbf{p}_k^{\mathrm{mach}}=\mathcal{D}^{\mathrm{mach}}(\mathbf{h}_k)\in[0,1]^{L_{\max}}$ collects the confidence scores.

\noindent\textbf{Target-presence head.}
The logit $\xi_k=\mathcal{D}^{\mathrm{pres}}(\mathbf{h}_k)\in\mathbb{R}$ is an auxiliary output. Its training loss encourages $\mathbf{h}_k$ to retain evidence of a vessel. The local presence score used for inference is the anchor $u_k$ from the node's temporal detector.

We write the five predictions of the local decoder as
\begin{equation}
    \begin{aligned}
        \mathbf{o}_k
        &=g_{\boldsymbol{\psi}}(\mathbf{m}_k)
        =\mathcal{D}(\mathbf{a}_k,\mathbf{h}_k)\\
        &=\bigl(p_k^{\mathrm{dir}},\,p_k^{\mathrm{bpf}},\,\mathbf{p}_k^{Z},\,
        \mathbf{p}_k^{\mathrm{mach}},\,\xi_k\bigr)\in\mathbb{R}^{d_{\mathrm{out}}},
    \end{aligned}
    \label{eq:p3_dist_dec}
\end{equation}
where $\mathcal{D}$ maps the anchors and shared features to the five outputs, and $\boldsymbol{\psi}$ denotes the trainable parameters of $\mathcal{F}$ and the five heads. With $N_{\mathrm{bpf}}$ bins on the common BPF grid, $d_{\mathrm{out}}=N_\varphi+N_{\mathrm{bpf}}+|\mathcal{Z}|+L_{\max}+1$. The pair $(\mathbf{a}_k,\mathbf{o}_k)$ summarizes the local evidence recovered from $\mathbf{m}_k$.

\subsubsection{Cross-Node Alignment and Aggregation}
\label{subsubsec:cross_node}

A single message may suggest several estimates of the same attribute. The fusion center compares the local evidence $(\mathbf{a}_k,\mathbf{o}_k)$ from different nodes to determine which estimates could originate from the same vessel. For example, each bearing in Fig.~\ref{fig:cross_stage_routing} defines a ray from the corresponding node. The two primary bearings are identical, so the primary rays run parallel. The intersection of the primary ray from node~$1$ and the secondary ray from node~$k$ determines the vessel's horizontal position.

\noindent\textbf{Position and source level.}
For any point $\mathbf{p}$ in the monitored region, we can use $\mathcal{G}$ to compute the bearing $\bar{\varphi}_k(\mathbf{p})$ at each node. A position gains support across nodes when these bearings agree with either anchor $\varphi_{k,1}$ or $\varphi_{k,2}$ and fall near peaks of $p_k^{\mathrm{dir}}$. A search over this region yields the candidate set $\mathcal{H}_{\mathrm{pos}}=\{\tilde{\mathbf{p}}_j\}_{j=1}^{J_{\mathrm{pos}}}\subset\mathbb{R}^2$, with $1\le J_{\mathrm{pos}}\le5$.

For each $\tilde{\mathbf{p}}_j$, the propagation map $\mathcal{M}$ provides the transmission losses needed to compare the received levels $L_k^{\mathrm{rec}}$ at a common source reference. We retain the source-level estimate $\tilde{L}_{\mathrm{s},j}$ with the position. A small spread in the compensated levels provides further support for $\tilde{\mathbf{p}}_j$.

\noindent\textbf{Propulsion frequencies and blade count.}
Several nodes may share a weak BPF peak even when their dominant peaks differ. We combine the distributions $p_k^{\mathrm{bpf}}(f)$ across nodes into a score $S_{\mathrm{bpf}}(f)$ that favors frequencies supported by several messages. Let $\operatorname{Peak}_q$ return the locations and values of the $q$ strongest separated peaks. The BPF candidate set $\mathcal{H}_{\mathrm{bpf}}$ draws on the frequencies in $\operatorname{Peak}_3(S_{\mathrm{bpf}})$, the direct estimates $f_k^{\mathrm{bpf}}$, and the indirect estimates $Z_k f_k^{\mathrm{s}}$ from~\eqref{eq:p3_bpf_relation}. For each BPF candidate $f\in\mathcal{H}_{\mathrm{bpf}}$, we retain a score for every blade count $Z\in\mathcal{Z}$ whose implied shaft frequency $f/Z$ lies within the shaft-frequency range in Table~\ref{tab:sim_params}. The score for $(f,Z)$ depends on the consistency of $f/Z$ with the local shaft estimates $f_k^{\mathrm{s}}$, the sideband scores $s_k^{\mathrm{side}}(Z)$ from nodes reporting a BPF close to $f$, and the blade-count probabilities $\mathbf{p}_k^Z$.

\noindent\textbf{Machinery frequencies.}
The harmonics of a given MFF may stand out at one node and fade into the noise at another. We compare the machinery anchors $\mathbf{a}_k^{\mathrm{mach}}$ across nodes and group estimates $f_{k,\ell}^{\mathrm{mach}}$ that are close in frequency. Each group contributes one frequency to $\mathcal{H}_{\mathrm{mach}}$. For each frequency in $\mathcal{H}_{\mathrm{mach}}$, the fusion center lists the supporting nodes and retains the harmonic counts, salience, and confidence scores from $\mathbf{p}_k^{\mathrm{mach}}$.

The candidate sets $\mathcal{H}=(\mathcal{H}_{\mathrm{pos}},\mathcal{H}_{\mathrm{bpf}},\mathcal{H}_{\mathrm{mach}})$, their associated estimates, and the support for each candidate across nodes form the cross-node evidence
\begin{equation}
    \mathbf{z}_{\mathrm{phy}}=\Psi_{\mathrm{phy}}\bigl(\{(\mathbf{a}_k,\mathbf{o}_k)\}_{k=1}^{K},\,\mathcal{K}\bigr)\in\mathbb R^{d_{\mathrm{phy}}}.
    \label{eq:p3_alignment}
\end{equation}%
The number $d_{\mathrm{phy}}$ of numerical entries varies with the retained candidates and their supporting nodes. 

A low candidate score can reflect weak evidence at every node or conflicting estimates from different nodes. To distinguish these cases, the fusion center also retains the local evidence from each message,
\begin{equation}
    \begin{aligned}
    \mathbf{z}_k^{\mathrm{loc}}=\bigl(&\operatorname{Sel}(\mathbf{a}_k),\,
        \operatorname{Peak}_{2}(p_k^{\mathrm{dir}}),\,
        \operatorname{Peak}_{1}(p_k^{\mathrm{bpf}}),\\
        &\mathbf{p}_k^Z,\,\max_{\ell}[\mathbf{p}_k^{\mathrm{mach}}]_\ell\bigr)\in\mathbb{R}^{d_{\mathrm{loc}}}.
    \end{aligned}
    \label{eq:p3_local_evidence_out}
\end{equation}%
Here $\operatorname{Sel}$ retains $u_k$, $\mathbf{a}_k^{\mathrm{dir}}$, and $\mathbf{a}_k^{\mathrm{prop}}$. From $\mathbf{a}_k^{\mathrm{lev}}$, it selects the broadband level $L_k^{\mathrm{rec}}$ and the four beamformed subband levels $L_{k,b}^{\mathrm{beam}}$. With $15+|\mathcal{Z}|$ selected anchor entries and two values per peak, $d_{\mathrm{loc}}=22+2|\mathcal{Z}|$. Both forms of evidence are available at the receiver from the same $K$ messages (Fig.~\ref{fig:cross_stage_routing}).

\subsection{LLM-Based Joint Inference}
\label{subsec:semantic_fusion}

\begin{figure*}[!t]
    \centering
    \includegraphics[width=\textwidth]{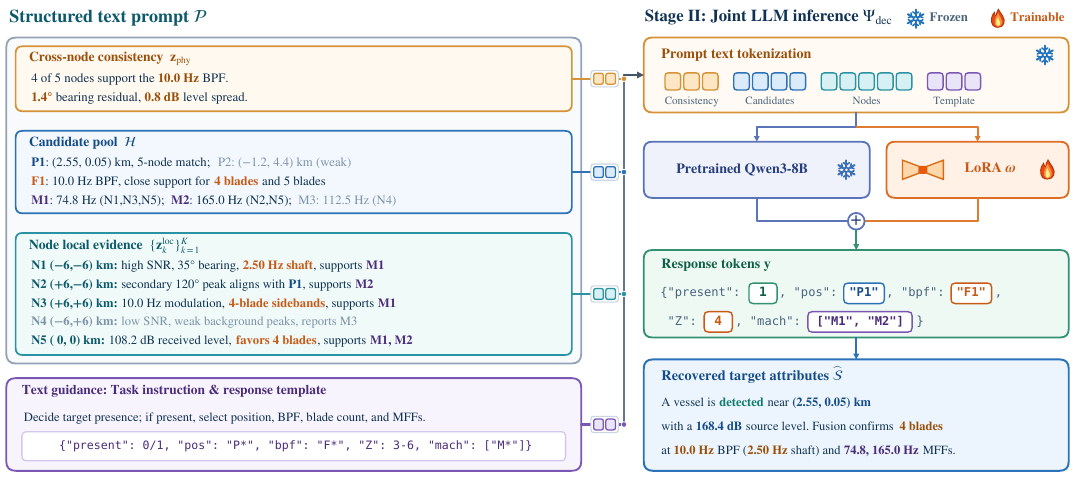}
    \caption{Joint LLM inference in Stage~II. The structured prompt $\mathcal{P}$ combines the cross-node and local evidence from Fig.~\ref{fig:cross_stage_routing} with task instructions and a response template. Tokenized prompt inputs pass through the frozen \texttt{Qwen3-8B} backbone and trainable LoRA adapter $\boldsymbol{\omega}$ to generate structured response tokens $\mathbf{y}$, from which the target attributes $\widehat{\mathcal{S}}$ are recovered.}
    \label{fig:message_alignment}
\end{figure*}

In Stage~I, physical alignment yields candidate positions and frequencies. The most reliable bearings and the strongest harmonic peaks may come from different nodes. In Stage~II, we use an LLM because it can follow the same task instructions across candidate lists of varying lengths. Through self-attention, it can relate each candidate to evidence from all $K$ messages. It generates its response autoregressively, so earlier choices can guide later predictions. For example, the selected BPF provides context for predicting the blade count.

\noindent\textbf{Prompt construction.}
We combine the cross-node evidence $\mathbf{z}_{\mathrm{phy}}$ in~\eqref{eq:p3_alignment} and the local evidence $\{\mathbf{z}_k^{\mathrm{loc}}\}_{k=1}^{K}$ in~\eqref{eq:p3_local_evidence_out} in a single structured text prompt $\mathcal{P}$ (Fig.~\ref{fig:message_alignment}). The prompt summarizes spatial and spectral consistency across nodes. It then lists the indexed candidate positions, BPFs, and MFFs (e.g., \texttt{P1}, \texttt{F1}, \texttt{M1}) with their supporting evidence, and instructs the LLM to select candidates by index. For each node $k$, we include its coordinates, local evidence $\mathbf{z}_k^{\mathrm{loc}}$, and the MFF candidates it supports.

\noindent\textbf{Joint inference.}
We fine-tune \texttt{Qwen3-8B} by learning the low-rank adaptation (LoRA) weights $\boldsymbol{\omega}$. Given the tokenized prompt $\mathcal{P}$, the model generates a structured response $\mathbf{y} = (y_1, \ldots, y_U)$ one token at a time. Each token $y_u$ depends on $\mathcal{P}$ and the preceding tokens $y_{<u}$. The response probability therefore factors as $P_{\boldsymbol{\omega}}(\mathbf{y} \mid \mathcal{P}) = \prod_{u=1}^{U} P_{\boldsymbol{\omega}}(y_u \mid \mathcal{P}, y_{<u})$.

To assess target presence, the LLM can use self-attention to compare the evidence for a common source in $\mathbf{z}_{\mathrm{phy}}$ with the node detection scores $u_k$ and local spectral peaks in $\{\mathbf{z}_k^{\mathrm{loc}}\}_{k=1}^{K}$. If the logit margin $\eta$ of the presence token $y_1$ falls below $\tau_{\mathrm{det}}$, the decoder sets $\hat{d} = 0$ and outputs $\widehat{\mathcal{S}} = (0, \varnothing)$.

Otherwise ($\hat{d} = 1$), the model first selects a candidate position. To select a BPF, it can compare the modulation peaks at nodes whose bearings agree with that position. When predicting $\widehat{Z}$, the model can compare the blade-count scores for the selected BPF in $\mathbf{z}_{\mathrm{phy}}$ with local shaft estimates $f_k^{\mathrm{s}}$ and blade-count probabilities $\mathbf{p}_k^{Z}$.

Finally, the LLM scores alternative lists of MFF candidates given $\mathcal{P}$, the selected position and BPF, and the predicted blade count. For each MFF candidate $c$, the decoder sums the normalized probabilities of the lists containing $c$ to obtain its marginal inclusion probability $\pi_c$. It retains the candidate if $\pi_c \ge \tau_{\mathrm{mach}}$.

\noindent\textbf{Target attribute output.}
Each selected candidate index directly yields the corresponding estimate in $\mathcal{H}$. For the selected position index $j$, the fusion center reports $\hat{\mathbf{p}} = \tilde{\mathbf{p}}_j$ and calibrates its paired Stage-I source-level estimate $\tilde{L}_{\mathrm{s},j}$ to obtain $\widehat{L}_{\mathrm{s}}$. The selected BPF $\hat{f}_{\mathrm{bpf}}$ and blade count $\widehat{Z}$ determine the shaft frequency $\hat{f}_{\mathrm{s}} = \hat{f}_{\mathrm{bpf}} / \widehat{Z}$, and the retained MFF candidates form $\hat{\mathbf{f}}_{\mathrm{mach}}$.

We thus obtain $\widehat{\mathcal{S}}=(\hat{d},\hat{\boldsymbol{\theta}})=\Psi_{\mathrm{dec}}\bigl(\mathbf{z}_{\mathrm{phy}},\{\mathbf{z}_k^{\mathrm{loc}}\}_{k=1}^{K}\bigr)$.
Following~\eqref{eq:p3_source_attributes}, the fusion center reports the estimated target attributes as
\begin{equation}
    \hat{\boldsymbol{\theta}}=
    \begin{cases}
        \varnothing, &\hat{d}=0,\\
        \bigl[\hat{\mathbf{p}}^\top,\widehat{L}_{\mathrm{s}},\hat{f}_{\mathrm{s}},\widehat{Z},\hat{\mathbf{f}}_{\mathrm{mach}}^\top\bigr]^\top, &\hat{d}=1.
    \end{cases}
    \label{eq:p3_joint_inference}
\end{equation}
When the decoder declares that no vessel is present, the system reports no attributes. 

\subsection{Two-Phase Task-Oriented Training}
\label{subsec:transceiver_training}

For each training segment $n=1,\ldots,N_{\mathrm{tr}}$ in $\mathcal{D}_{\mathrm{tr}}$, the $K$ observations $\{\mathbf{X}_k^{(n)}\}_{k=1}^{K}$ correspond to the same target attributes $\mathcal{S}^{(n)}$. We use these attributes to supervise both local evidence encoding and joint inference at the fusion center. In Phase 1, we keep the physical front end and the temporal detector fixed while jointly training the spectral encoder and local decoder to preserve task-relevant evidence in each message. In Phase 2, we fine-tune the LLM at the fusion center to interpret all $K$ messages jointly.

\noindent\textbf{Phase~1. Learning to convey local evidence.}
The anchor block in~\eqref{eq:p3_packet_blocks} carries the local estimates. To assess these estimates, all five heads in Section~\ref{subsubsec:local_decoding} draw on the same spectral representation $\mathbf{h}_k$ derived from the decoded tokens $\mathbf{t}_k$ in~\eqref{eq:p3_shared_decoder}. Their prediction errors guide the spectral encoder $\mathcal{E}$ toward features that remain informative. The $N_{\mathrm{tr}}$ training segments provide different numbers of valid targets for the five heads. Within each mini-batch, we average each head's loss over its valid targets. We then update the encoder parameters $\boldsymbol{\vartheta}$ and decoder parameters $\boldsymbol{\psi}$ jointly to minimize
\begin{equation}
    \thickmuskip=3mu \medmuskip=2.5mu
    \mathcal{L}_{\mathrm{loc}}
    =\mathcal{L}_{\mathrm{pres}}+\mathcal{L}_{\mathrm{dir}}+\mathcal{L}_{\mathrm{bpf}}
    +\lambda_Z\mathcal{L}_Z+\lambda_{\mathrm{mach}}\mathcal{L}_{\mathrm{mach}}.
    \label{eq:p3_enc_loss}
\end{equation}
The auxiliary presence loss supervises $\xi_k$ for every node and segment. For segments with a vessel, the remaining terms supervise the angular offset, BPF ratio, blade count, and confidence in each reported MFF. The weights $\lambda_Z$ and $\lambda_{\mathrm{mach}}$ control the contributions of the last two tasks. In the forward pass, FSQ rounds the encoder outputs to discrete levels. During backpropagation, we use a straight-through estimator that treats rounding as the identity function~\cite{mentzer2024fsq}.

\noindent\textbf{Phase~2. Learning to infer target attributes.}
The loss in~\eqref{eq:p3_enc_loss} evaluates the predictions from each message separately. To learn which candidates the messages support jointly, the LLM receives both the cross-node evidence in~\eqref{eq:p3_alignment} and the local evidence in~\eqref{eq:p3_local_evidence_out}.

For prompt $\mathcal{P}^{(n)}$, the first response token $y_1^{(n)}$ specifies target presence $d^{(n)}\in\{0,1\}$. When a vessel is present, the target response also includes the position and BPF candidates closest to the true values, the true blade count, and all matching MFF candidates. Position candidate $j$ specifies both $\tilde{\mathbf{p}}_j$ and its associated source-level estimate $\tilde{L}_{\mathrm{s},j}$, while the BPF and blade count determine the shaft frequency.

We keep the spectral encoder, local decoder, and pretrained LLM weights fixed and update only the LoRA parameters $\boldsymbol{\omega}$~\cite{hu2022lora}. For each response token $y_u^{(n)}$, the autoregressive loss is $\ell_{n,u}=-\ln P_{\boldsymbol{\omega}}(y_u^{(n)}\mid\mathcal{P}^{(n)},y_{<u}^{(n)})$. For each response, we average the $U_n$ token losses with weights $\gamma_{n,u}$ and give the presence token additional weight. The weight $\beta_{d^{(n)}}$ depends on whether a vessel is present. We apply this weight to the entire loss for segment $n$ and average over the $N_{\mathrm{tr}}$ segments,
\begin{equation}
    \thickmuskip=3mu \medmuskip=2.5mu
    \mathcal{L}_{\mathrm{joint}}
    =\frac{1}{N_{\mathrm{tr}}}\sum_{n=1}^{N_{\mathrm{tr}}}
    \beta_{d^{(n)}}\!\biggl(
    \frac{\sum_{u=1}^{U_n}\gamma_{n,u}\ell_{n,u}}
         {\sum_{u=1}^{U_n}\gamma_{n,u}}
    +\lambda_{\mathrm{det}}\ell_{n,1}\biggr).
    \label{eq:p3_lora_loss}
\end{equation}%
In a response, \texttt{1}, \texttt{P1}, \texttt{F1}, \texttt{4}, and \texttt{M1} can denote presence, position, BPF, blade count, and an MFF, respectively. We assign larger weights $\gamma_{n,u}$ to tokens containing digits or the closing square bracket of the MFF list. Formatting tokens such as quotation marks, colons, and commas receive smaller weights.

The additional term $\lambda_{\mathrm{det}}\ell_{n,1}$ places greater weight on presence because the fusion center reports a vessel's physical attributes only after a positive detection. 

\section{Experimental Results}
\label{sec:experiments}

\subsection{Experimental Setup}
\label{subsec:exp_setup}

\subsubsection{Simulated Waveguide and Source Synthesis}
\label{subsubsec:simulation}
\begin{figure}[!t]
    \centering
    \includegraphics[width=\columnwidth]{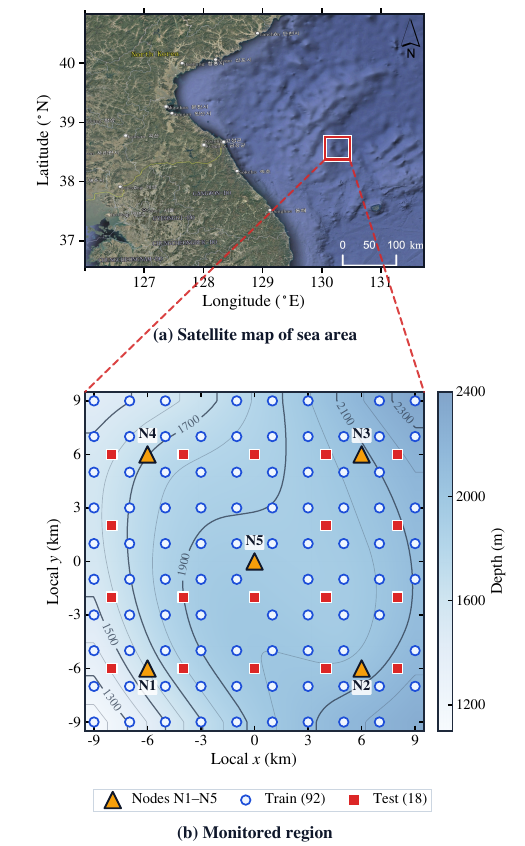}
    \caption{Underwater sensing network simulation. (a)~Location off the east coast of Korea. (b)~Bathymetry, sensing nodes, and source positions for training and testing.}
    \label{fig:waveguide_geom}
\end{figure}

We simulate a network of five sensing nodes in an $18\,\mathrm{km}\times18\,\mathrm{km}$ region off the east coast of Korea, as shown in Fig.~\ref{fig:waveguide_geom}. Water depths range from $1{,}135$ to $2{,}378\,\mathrm{m}$. Each node records $30\,\mathrm{s}$ of acoustic data with a circular array of $16$ hydrophones. Table~\ref{tab:sim_params} lists the main experimental settings.

We synthesize vessel noise using the source model in Part~I~\cite{zhang2026part1}. It combines shaft and blade-passing harmonics, two sets of machinery harmonics, and periodically modulated broadband noise. We measure both the source level $L_{\mathrm{s}}$ and the received level $L_k^{\mathrm{rec}}$ over $\mathcal{B}=(0.5,1000]\,\mathrm{Hz}$. Source levels in the test set range from $154.34$ to $174.62\,\mathrm{dB}$. 

To simulate propagation from the vessel to each hydrophone, we use BELLHOP ray tracing~\cite{jensen2011computational}. We construct the impulse response $h_{k,m}(t)$ in~\eqref{eq:p3_observation} from the amplitude, phase, and travel time of each arrival. We simulate $100$ source positions on a uniform $10\times10$ grid. At $8$ of these positions, the low-frequency array response at one node failed to converge as we increased the number of rays. For each of the remaining $92$ positions, we compute the broadband transmission loss to each node from the simulated channel responses and store the five losses in the offline propagation map $\mathcal{M}$. 

\subsubsection{Dataset Splits and Implementation Details}
\label{subsubsec:data_splits}

We use single-channel background recordings from UniqueShip~\cite{hashemi2026uniqueship} to simulate spatially correlated ambient noise at each node. We use recordings from $49$ days for training, $11$ for validation, and $11$ for testing, with no overlap in recording dates. An isotropic diffuse sound field model determines the correlations between hydrophones within each array. The same vessel produces different SNRs at different nodes because both propagation loss and local noise vary with location. We therefore group the results by the background noise level $\mathrm{NL}_0$. In the $40$--$800\,\mathrm{Hz}$ band, we set $\mathrm{NL}_0$ to $85$, $95$, $105$, $110$, or $115\,\mathrm{dB}$ re $1\,\mu\mathrm{Pa}$.

We divide the simulated vessels into three disjoint groups of $1{,}440$ for training, $96$ for validation, and $96$ for testing. We simulate each training vessel at one of the $92$ reference positions under all five noise levels, yielding $7{,}200$ target-present intervals. We add $1{,}440$ background-only intervals. To account for this imbalance in the $N_{\mathrm{tr}}=8{,}640$ training intervals, we set $\beta_0=4$ for background-only intervals and $\beta_1=1$ for target-present intervals in~\eqref{eq:p3_lora_loss}.

We calibrate the decision thresholds on the $768$ validation intervals. As shown in Fig.~\ref{fig:waveguide_geom}(b), we place the test vessels at $18$ locations between the reference grid points to evaluate localization at unseen positions. The test set contains $1{,}583$ intervals, including $288$ background-only intervals. The source-to-node slant ranges span $2.00$ to $18.44\,\mathrm{km}$. Each test vessel has two MFFs. Across vessels, shaft frequencies range from $1.34$ to $2.65\,\mathrm{Hz}$ and BPFs from $4.16$ to $12.22\,\mathrm{Hz}$.

\begin{table}[!t]
    \centering
    \caption{Main Experimental Settings}
    \label{tab:sim_params}
    \renewcommand{\arraystretch}{1.12}
    \setlength{\tabcolsep}{4pt}
    \footnotesize
    \begin{tabular}{@{}>{\raggedright\arraybackslash}p{0.49\columnwidth}|>{\raggedleft\arraybackslash}p{\dimexpr0.51\columnwidth-2\tabcolsep-\arrayrulewidth\relax}@{}}
        \toprule
        \textbf{Parameter} & \textbf{Setting} \\
        \midrule
        \multicolumn{2}{c}{\textit{\textbf{Array and Observation Settings}}} \\
        \midrule
        Nodes / hydrophones per node & $5$ / $16$ \\
        Array radius & $3\,\mathrm{m}$ \\
        Source / receiver depth & $10\,\mathrm{m}$ / $30\,\mathrm{m}$ \\
        Sampling rate / duration & $16\,\mathrm{kHz}$ / $30\,\mathrm{s}$ \\
        \midrule
        \multicolumn{2}{c}{\textit{\textbf{Dataset Splits (Training / Validation / Test)}}} \\
        \midrule
        Distinct vessels & $1{,}440$ / $96$ / $96$ \\
        Target-present intervals & $7{,}200$ / $480$ / $1{,}295$ \\
        Background-only intervals & $1{,}440$ / $288$ / $288$ \\
        Total intervals & $8{,}640$ / $768$ / $1{,}583$ \\
        \midrule
        \multicolumn{2}{c}{\textit{\textbf{Acoustic Analysis}}} \\
        \midrule
        MVDR frequency band & $64$--$600\,\mathrm{Hz}$ \\
        DEMON carrier band $\mathcal{B}_{\mathrm{dem}}$ & $[220,550]\,\mathrm{Hz}$ \\
        Subband edges & $40,64,160,400,801\,\mathrm{Hz}$ \\
        Shaft-frequency range & $[1.20,3.25]\,\mathrm{Hz}$ \\
        \midrule
        \multicolumn{2}{c}{\textit{\textbf{Semantic Message}}} \\
        \midrule
        Message length $B$ per node & $512$\,bits ($64$\,B) \\
        Anchor / spectral / padding bits & $286$ / $225$ / $1$ \\
        Token matrix $M_{\mathrm{spec}}\times d_{\mathrm{q}}$ & $23\times4$ \\
        FSQ levels & $(7,5,5,5)$ \\
        \midrule
        \multicolumn{2}{c}{\textit{\textbf{Training}}} \\
        \midrule
        Codec epochs / batch size & $40$ / $256$ \\
        Codec peak learning rate & $2\times10^{-3}$ (OneCycle) \\
        LoRA rank / $\alpha$ / dropout & $16$ / $32$ / $0.05$ \\
        LoRA learning rate (cosine) & $1.2\times10^{-4}\to1.2\times10^{-5}$ \\
        Loss weights $(\lambda_Z,\lambda_{\mathrm{mach}},\lambda_{\mathrm{det}})$ & $(0.5,2,0.75)$ \\
        \bottomrule
    \end{tabular}
\end{table}

The directional, modulation, and tonal branches of $\mathcal{E}$ process $N_\varphi=360$ azimuth bins, $N_r=561$ normalized DEMON bins over $r \in [0.2, 3.0]$, and $N_f=1{,}201$ LOFAR bins over $[0,600]\,\mathrm{Hz}$, respectively.
The machinery branch processes a $16\times5$ harmonic slice for each of up to three estimated MFFs. The blade-count branch uses $44$ sideband features for $\mathcal{Z}=\{3,4,5,6\}$. The encoder orders the tokens as in~\eqref{eq:p3_spectral_encoder}. With FSQ levels $(7,5,5,5)$~\cite{mentzer2024fsq}, each token has $875$ possible values, so we can encode all $23$ tokens in $B_{\mathrm{spec}}=225$ bits. The anchor block reserves space for three MFFs and occupies $B_{\mathrm{anc}}=286$ bits regardless of the number reported. The shared MLP $\mathcal{F}$ has two fully connected layers. The decoder maps the $N_r$ probabilities from the BPF head to $N_{\mathrm{bpf}}=320$ frequency bins spaced $0.05\,\mathrm{Hz}$ apart.

We use five-fold cross-fitting to train the LLM on predictions that reflect the codec's performance on unseen data. All observations from the same source position belong to one fold. For background-only intervals, each node keeps recordings from the same day in one fold. We hold out each fold in turn, train the codec on the other four, and use its predictions on the held-out fold to construct the LLM training prompts. We minimize~\eqref{eq:p3_enc_loss} using AdamW with a weight decay of $10^{-4}$. Table~\ref{tab:sim_params} lists the training schedule and loss weights. For validation and testing, we use a single preselected codec trained on four of the five folds. This choice keeps the codec training size consistent with that used to construct the LLM training prompts. Each node transmits one $64$-byte message per interval.

In Phase~2, we use \texttt{Qwen3-8B} and apply LoRA to the query, key, value, and output projections of its attention layers. We minimize~\eqref{eq:p3_lora_loss} using AdamW with the cosine schedule and presence loss weight $\lambda_{\mathrm{det}}$ in Table~\ref{tab:sim_params}. We set $\gamma_{n,u}=2.5$ for tokens containing a digit or a closing square bracket and $0.5$ for all other tokens, including the end token.


\begin{table*}[!t]
    \centering
    \caption{Overall Target Sensing Performance and Ablation on the Test Set}
    \label{tab:main_2x2}
    \renewcommand{\arraystretch}{1.10}
    \setlength{\tabcolsep}{1.45pt}
    \scriptsize
    \begin{tabular*}{\textwidth}{@{\extracolsep{\fill}}cll*{13}{c}@{}}
        \toprule
        \multicolumn{3}{c}{Configuration} &
        \multicolumn{3}{c}{Detection} &
        \multicolumn{4}{c}{Localization} &
        Source level &
        \multicolumn{4}{c}{Propulsion accuracy} &
        Machinery \\
        \cmidrule(lr){1-3}\cmidrule(lr){4-6}\cmidrule(lr){7-10}\cmidrule(lr){11-11}\cmidrule(lr){12-15}\cmidrule(lr){16-16}
        $K$ & Message & Decoder & BalAcc & PD & FAR & Loc. MAE & Med. & DOA & Range & SL MAE & BPF & $f_{\mathrm{s}}$ & $Z$ & Joint acc. & MFF F1 \\
        & & & (\%) $\uparrow$ & (\%) $\uparrow$ & (\%) $\downarrow$ & (m) $\downarrow$ & (m) $\downarrow$ & ($^\circ$) $\downarrow$ & (m) $\downarrow$ & (dB) $\downarrow$ & (\%) $\uparrow$ & (\%) $\uparrow$ & (\%) $\uparrow$ & (\%) $\uparrow$ & (\%) $\uparrow$ \\
        \midrule
        $1$ & Anchors + spectral tokens & w/o LLM & 93.43 & 89.58 & 2.71 & 3743.3 & 3636.3 & 6.45 & 3489.9 & 2.25 & 71.95 & 57.64 & 64.19 & 56.60 & 66.20 \\
        $1$ & Anchors + spectral tokens & + Qwen3-8B LoRA & 94.04 & 89.82 & 1.74 & 3743.3 & 3636.3 & 6.45 & 3489.9 & 2.25 & 72.54 & 60.02 & 65.02 & 58.44 & 65.38 \\
        \midrule
        $5$ & Physical descriptors only & w/o LLM & 97.90 & 96.83 & 1.04 & 323.7 & 60.0 & 1.72 & 189.4 & 1.16 & 85.33 & 69.65 & 73.05 & 68.96 & 70.11 \\
        $5$ & Physical descriptors only & + Qwen3-8B LoRA & 98.15 & \textbf{97.68} & 1.39 & 316.7 & 60.0 & 1.68 & 188.3 & 1.16 & \textbf{87.03} & \textbf{75.52} & \textbf{77.68} & \textbf{74.52} & 74.79 \\
        \midrule
        $5$ & Anchors + spectral tokens & w/o LLM & 98.13 & 97.30 & 1.04 & 276.3 & \textbf{44.7} & 1.49 & 165.4 & \textbf{1.15} & 85.33 & 72.12 & 74.98 & 71.43 & 77.98 \\
        $5$ & Anchors + spectral tokens & + Qwen3-8B LoRA & \textbf{98.48} & 97.30 & \textbf{0.35} & \textbf{260.9} & \textbf{44.7} & \textbf{1.38} & \textbf{157.8} & \textbf{1.15} & 86.95 & 73.98 & 75.60 & 73.13 & \textbf{79.37} \\
        \bottomrule
    \end{tabular*}
\end{table*}

\begin{figure*}[!t]
    \centering
    \includegraphics[width=\textwidth]{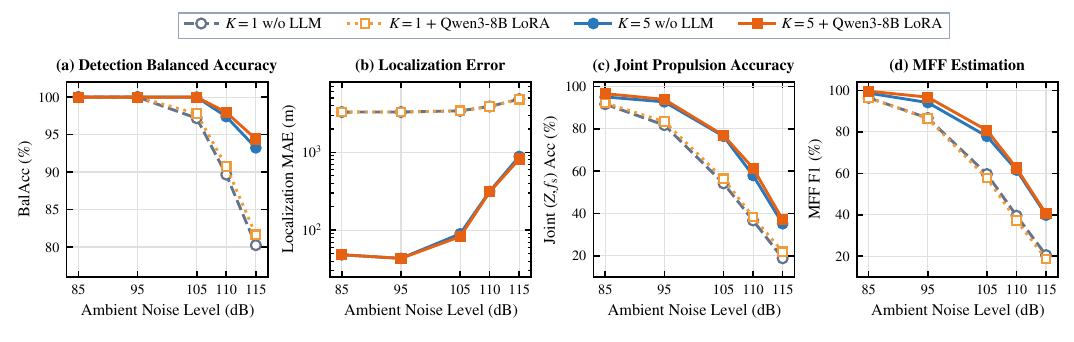}
    \caption{Sensing performance across five noise levels using messages with physical anchors and spectral tokens. (a)~Balanced accuracy. (b)~Localization MAE on a logarithmic scale. (c)~Joint propulsion accuracy. (d)~MFF F1.}
    \label{fig:noise_curves}
\end{figure*}

\subsubsection{Evaluation Metrics}
\label{subsubsec:eval_protocol}
To evaluate attribute estimation independently of detection, we consider all target-present intervals, including missed detections. For the LLM decoder, we fix the presence field to 1 and generate the remaining attributes autoregressively.

The probability of detection (PD) is the proportion of target-present intervals in which the system detects the vessel. The false alarm rate (FAR) is the proportion of background-only intervals in which the system incorrectly reports a vessel. Balanced accuracy (BalAcc) gives equal weight to the two classes by averaging PD and the correct rejection rate $1-\mathrm{FAR}$.

We evaluate attribute estimation on every interval containing a vessel, including missed detections. We report the mean absolute error (MAE) in source level (SL), direction of arrival (DOA), and slant range. We derive the DOA and slant range at each node from the estimated vessel position. For horizontal localization, we report the mean (Loc. MAE) and median (Med.) of the position error $\|\hat{\mathbf{p}}-\mathbf{p}\|_2$.

We count a BPF or shaft frequency estimate as correct if its absolute error is at most $0.05\,\mathrm{Hz}$. A blade-count estimate is correct if it matches $Z$ exactly. Joint propulsion accuracy (Joint acc.) is the percentage of target-present intervals in which both the shaft frequency and blade count satisfy these criteria.

We match estimated and true MFFs one to one within each interval using a relative tolerance of $0.3\%$. We count true positives, false positives, and false negatives across all target-present intervals and report the resulting micro-averaged F1 score (MFF F1).

\begin{table*}[!t]
    \centering
    \caption{Five-Node Sensing Performance Across Noise Levels Using Physical Anchors and Spectral Tokens}
    \label{tab:noise_breakdown}
    \renewcommand{\arraystretch}{1.10}
    \setlength{\tabcolsep}{5.0pt}
    \footnotesize
    \begin{tabular*}{\textwidth}{@{\extracolsep{\fill}}cclccccccc@{}}
        \toprule
        $\mathrm{NL}_0$ & Median received SNR & \multirow{2}{*}{Decoder} &
        BalAcc & PD & FAR & Loc. MAE & SL MAE &
        Joint acc. & MFF F1 \\
        (dB) & (dB) & &
        (\%) $\uparrow$ & (\%) $\uparrow$ & (\%) $\downarrow$ &
        (m) $\downarrow$ & (dB) $\downarrow$ &
        (\%) $\uparrow$ & (\%) $\uparrow$ \\
        \midrule
        \multirow{2}{*}{All} & \multirow{2}{*}{$-13.15$}
         & w/o LLM & 98.13 & \textbf{97.30} & 1.04 & 276.3 & \textbf{1.15} & 71.43 & 77.98 \\
         & & + Qwen3-8B LoRA & \textbf{98.48} & \textbf{97.30} & \textbf{0.35} & \textbf{260.9} & \textbf{1.15} & \textbf{73.13} & \textbf{79.37} \\
        \midrule
        \multirow{2}{*}{$85$} & \multirow{2}{*}{$+4.58$}
         & w/o LLM & \textbf{100.00} & \textbf{100.00} & \textbf{0.00} & \textbf{48.3} & \textbf{1.00} & 94.98 & 98.66 \\
         & & + Qwen3-8B LoRA & \textbf{100.00} & \textbf{100.00} & \textbf{0.00} & \textbf{48.3} & \textbf{1.00} & \textbf{96.53} & \textbf{99.61} \\
        \midrule
        \multirow{2}{*}{$95$} & \multirow{2}{*}{$-5.42$}
         & w/o LLM & \textbf{100.00} & \textbf{100.00} & \textbf{0.00} & \textbf{43.4} & \textbf{1.01} & 92.66 & 94.12 \\
         & & + Qwen3-8B LoRA & \textbf{100.00} & \textbf{100.00} & \textbf{0.00} & \textbf{43.4} & \textbf{1.01} & \textbf{93.82} & \textbf{96.73} \\
        \midrule
        \multirow{2}{*}{$105$} & \multirow{2}{*}{$-15.42$}
         & w/o LLM & \textbf{100.00} & \textbf{100.00} & \textbf{0.00} & 89.7 & \textbf{1.09} & 76.45 & 77.85 \\
         & & + Qwen3-8B LoRA & \textbf{100.00} & \textbf{100.00} & \textbf{0.00} & \textbf{82.6} & \textbf{1.09} & \textbf{76.83} & \textbf{80.72} \\
        \midrule
        \multirow{2}{*}{$110$} & \multirow{2}{*}{$-20.42$}
         & w/o LLM & 97.39 & 96.53 & \textbf{1.75} & 315.0 & \textbf{1.21} & 57.92 & 61.58 \\
         & & + Qwen3-8B LoRA & \textbf{97.96} & \textbf{97.68} & \textbf{1.75} & \textbf{310.1} & \textbf{1.21} & \textbf{61.39} & \textbf{62.56} \\
        \midrule
        \multirow{2}{*}{$115$} & \multirow{2}{*}{$-25.42$}
         & w/o LLM & 93.23 & \textbf{89.96} & 3.51 & 885.1 & \textbf{1.47} & 35.14 & 39.82 \\
         & & + Qwen3-8B LoRA & \textbf{94.40} & 88.80 & \textbf{0.00} & \textbf{820.1} & \textbf{1.47} & \textbf{37.07} & \textbf{40.47} \\
        \bottomrule
    \end{tabular*}\\[3pt]
    \begin{minipage}{\textwidth}
    \footnotesize\raggedright
    \end{minipage}
\end{table*}

\subsection{Sensing Performance and Ablation}
\label{subsec:overall_results}

\subsubsection{Compared with Single-Node Sensing}
\label{subsubsec:multinode_gains}
To measure the improvement over single-node sensing ($K=1$), we compare it with five-node fusion ($K=5$) in Table~\ref{tab:main_2x2}. In both settings, each node transmits physical anchors and spectral tokens in a $64$-byte message. For $K=1$, each node records and processes its observations independently. We evaluate the decoder on one node at a time and average each metric across the five nodes. A single bearing leaves the range undetermined, so we place the position estimate along the primary bearing at $55\%$ of the distance to the boundary of the monitored region. Both settings use the same regression model to estimate source level from local measurements and the predicted transmission loss. For $K=5$, we take the median of the five estimates at each candidate position.

With \texttt{Qwen3-8B LoRA}, five-node fusion raises PD from $89.82\%$ to $97.30\%$ and reduces FAR from $1.74\%$ to $0.35\%$. BalAcc increases from $94.04\%$ to $98.48\%$. Combining bearings from multiple nodes reduces the mean position error from $3{,}743.3$ to $260.9\,\mathrm{m}$. The median falls from $3{,}636.3$ to $44.7\,\mathrm{m}$, so at least half of the five-node estimates lie within $44.7\,\mathrm{m}$ of the true position. Source-level MAE falls from $2.25$ to $1.15\,\mathrm{dB}$.

The messages also provide complementary spectral evidence when a harmonic peak is weak at one node. Joint propulsion accuracy rises from $58.44\%$ to $73.13\%$, and MFF F1 rises from $65.38\%$ to $79.37\%$. Five-node fusion also improves both metrics without the LLM.

\subsubsection{Improvements from LLM-Based Joint Inference}
\label{subsubsec:llm_gains}
Each pair of rows in Table~\ref{tab:main_2x2} shows the effect of LLM-based joint inference for the same messages and Stage~I candidates. The baseline (\texttt{w/o LLM}) uses class-balanced logistic regression for detection and rules calibrated on the validation set for attribute estimation. With \texttt{Qwen3-8B LoRA}, the decoder jointly interprets the evidence as described in Section~\ref{subsec:semantic_fusion}.

When five nodes transmit anchors and spectral tokens, adding the LLM leaves PD unchanged at $97.30\%$. The LLM reduces FAR from $1.04\%$ to $0.35\%$ and the mean localization error from $276.3$ to $260.9\,\mathrm{m}$. The median remains $44.7\,\mathrm{m}$. BPF accuracy increases from $85.33\%$ to $86.95\%$, and joint propulsion accuracy increases from $71.43\%$ to $73.13\%$.

The effect on MFF estimation depends on the number of nodes. With five nodes, the LLM can compare support for each frequency across messages, and MFF F1 increases from $77.98\%$ to $79.37\%$. With one node, MFF F1 falls from $66.20\%$ to $65.38\%$, while joint propulsion accuracy improves from $56.60\%$ to $58.44\%$.

\subsubsection{Improvements from Task-Oriented Semantic Messages}
\label{subsubsec:equal_rate}
We compare two message formats under the same bandwidth constraint. Every $30\,\mathrm{s}$, each node sends $64$ bytes containing either physical descriptors alone or physical anchors and learned spectral tokens. With five nodes and no LLM, the proposed message reduces the mean localization error from $323.7$ to $276.3\,\mathrm{m}$. Joint propulsion accuracy increases from $68.96\%$ to $71.43\%$, and MFF F1 increases from $70.11\%$ to $77.98\%$.

With \texttt{Qwen3-8B LoRA}, the proposed message reduces FAR from $1.39\%$ to $0.35\%$ and the mean localization error from $316.7$ to $260.9\,\mathrm{m}$. MFF F1 rises from $74.79\%$ to $79.37\%$. The message containing only physical descriptors retains secondary DEMON peaks explicitly. With the proposed message, blade-count accuracy falls from $77.68\%$ to $75.60\%$, and joint propulsion accuracy falls from $74.52\%$ to $73.13\%$.

\subsection{Sensing Performance Across Noise Levels}
\label{subsec:noise_breakdown}

\subsubsection{Effect of Noise on Multi-Node Fusion}
\label{subsubsec:ambient_noise}
Fig.~\ref{fig:noise_curves} compares single-node sensing and five-node fusion across five ambient noise levels $\mathrm{NL}_0$, both with and without the LLM.
At $85$ and $95\,\mathrm{dB}$, all four configurations achieve $100\%$ BalAcc. As noise increases, detection performance declines more rapidly at a single node. At $115\,\mathrm{dB}$, BalAcc exceeds $90\%$ with five nodes and falls below $85\%$ with a single node, both with and without the LLM (Fig.~\ref{fig:noise_curves}(a)).

For localization, multiple nodes offer an advantage even at low noise levels (Fig.~\ref{fig:noise_curves}(b)). Bearings from different nodes help resolve the range ambiguity of a single bearing. Even at $115\,\mathrm{dB}$, the mean position error remains below $1\,\mathrm{km}$ with five nodes and exceeds $4\,\mathrm{km}$ with a single node.

Joint propulsion accuracy and MFF F1 decline with increasing noise (Fig.~\ref{fig:noise_curves}(c) and (d)). Five-node fusion improves both metrics across the full noise range. The advantage is greatest at the three highest noise levels, where harmonics obscured at one node may still be visible at another.

\subsubsection{Effect of LLM Inference Across Noise Levels}
\label{subsubsec:llm_noise}
Table~\ref{tab:noise_breakdown} shows how LLM-based joint inference improves five-node sensing across different noise levels. For each target-present interval, we compute the received SNR at each node in the $(64,600]\,\mathrm{Hz}$ band. We average the target and noise powers separately over the hydrophones and express their ratio in decibels. At each noise level, we report the median of these SNRs across all five nodes and all target-present intervals. As $\mathrm{NL}_0$ rises from $85$ to $115\,\mathrm{dB}$, the median received SNR falls from $+4.58$ to $-25.42\,\mathrm{dB}$.

At noise levels up to $105\,\mathrm{dB}$, the baseline with Stage~I physical alignment detects every vessel without false alarms. The same holds when the LLM performs joint inference in Stage~II. At $110\,\mathrm{dB}$, adding \texttt{Qwen3-8B LoRA} raises PD from $96.53\%$ to $97.68\%$ at the same FAR of $1.75\%$. At $115\,\mathrm{dB}$, the higher BalAcc comes from fewer false alarms. FAR falls from $3.51\%$ to zero, while PD decreases from $89.96\%$ to $88.80\%$.

Adding Stage~II leaves the mean localization error unchanged at $85$ and $95\,\mathrm{dB}$ and reduces it at the three higher noise levels. The largest reduction occurs at $115\,\mathrm{dB}$, from $885.1$ to $820.1\,\mathrm{m}$. The source-level MAE remains unchanged at $1.15\,\mathrm{dB}$.
LLM-based joint inference improves joint propulsion accuracy and MFF F1 at all five noise levels. The largest increase in joint propulsion accuracy occurs at $110\,\mathrm{dB}$, from $57.92\%$ to $61.39\%$. MFF F1 increases most at $105\,\mathrm{dB}$, from $77.85\%$ to $80.72\%$.

\section{Conclusion and Perspectives}
\label{sec:conclusion}

In this paper, we extended the UPD framework to cooperative underwater sensing through semantic fusion. Each node sends a message containing physical anchors and learned spectral tokens. The anchors convey local estimates of bearing, received level, and characteristic frequencies. The tokens preserve spectral features that help the fusion center assess these estimates. In Stage~I, the fusion center decodes each message and uses the node locations and propagation map to determine which estimates are consistent with a common source. In Stage~II, the LLM compares the resulting candidates with the evidence from each node to detect the vessel and estimate its attributes. Simulation results show that combining messages from five nodes improves detection and localization over single-node sensing. At the same message length, the proposed messages also improve localization and MFF estimation over physical descriptors alone.

Extending this framework to decentralized networks without a central fusion center requires nodes to exchange, align, and fuse semantic messages over local neighborhoods with partial knowledge bases. Practical deployments involving nodes with different computational capacities also call for adaptive encoding complexity and message bit budgets, allowing resource-limited nodes to transmit compact physical anchors while more capable nodes process richer spectral tokens or perform semantic fusion. Furthermore, incorporating semantic fusion into multi-target tracking across consecutive windows would enable the LLM to accumulate cross-node evidence over time and resolve ambiguous local estimates through target motion.

\bibliographystyle{ieeetr}
\bibliography{Part3_References}

\end{document}